\documentclass[final,3p,times]{elsarticle}
\usepackage{amssymb}
\usepackage{lipsum}
\usepackage{graphicx}
\usepackage{color}
\usepackage{bm}
\usepackage{amsmath}
\usepackage{slashed}
\usepackage{mathrsfs}
\usepackage[normalem]{ulem}
\usepackage{comment}

\usepackage{dcolumn}% Align table columns on decimal point
\usepackage{hyperref}
\hypersetup{colorlinks=true, citecolor=blue, urlcolor=blue, linkcolor=blue}
\usepackage{epstopdf}
\usepackage{subcaption}

\usepackage{tikz}
\definecolor{randomFill}{HTML}{D5E8D4}
\definecolor{randomLine}{HTML}{82B366}
\definecolor{nonrandomFill}{HTML}{F8CECC}
\definecolor{nonrandomLine}{HTML}{B85450}

\DeclareMathOperator{\const}{const}
\DeclareMathOperator{\sech}{sech}

\journal{Physica A: Statistical Mechanics and its Applications}

\begin{document}

\begin{frontmatter}

%% Title, authors and addresses

%% use the tnoteref command within \title for footnotes;
%% use the tnotetext command for theassociated footnote;
%% use the fnref command within \author or \affiliation for footnotes;
%% use the fntext command for theassociated footnote;
%% use the corref command within \author for corresponding author footnotes;
%% use the cortext command for theassociated footnote;
%% use the ead command for the email address,
%% and the form \ead[url] for the home page:
%% \title{Title\tnoteref{label1}}
%% \tnotetext[label1]{}
%% \author{Name\corref{cor1}\fnref{label2}}
%% \ead{email address}
%% \ead[url]{home page}
%% \fntext[label2]{}
%% \cortext[cor1]{}
%% \affiliation{organization={},
%%             addressline={},
%%             city={},
%%             postcode={},
%%             state={},
%%             country={}}
%% \fntext[label3]{}

\title{Premature thermodynamic limits: A statistical-mechanical model of the law of small numbers and cognitive crossover}

\author[first]{Zhen Li}
\ead{li-zhen@g.ecc.u-tokyo.ac.jp}
\affiliation[first]{organization={Department of Complexity Science and Engineering, Graduate School of Frontier Sciences, The University of Tokyo},
            city={Kashiwa},
            postcode={277-8561}, 
            state={Chiba},
            country={Japan}}

%% Abstract
\begin{abstract}
Human observers display seemingly contradictory sequential prediction biases under the law of small numbers, expecting short streaks to reverse (the gambler's fallacy) yet prolonged streaks to continue (the hot-hand effect).
Modeling binary outcomes as a one-dimensional spin chain and motivated by a coarse-graining heuristic of subjective randomness, we formulate a minimal statistical-mechanical model of these biases based on premature thermodynamic limits: imposing the asymptotic equilibrium mean onto finite memory windows induces a Kac-type antiferromagnetic Hamiltonian with constraint strength $\lambda$ and exponentially decaying memory $\gamma^{|i-j|}$, yielding short-scale fluctuation suppression and long-scale variance compression.
Under a causal sequential protocol with a fixed external field, this model accounts for the gambler's fallacy, quantitatively fits empirical next-outcome reversal judgments, and recovers game-design pseudo-random distributions in the non-forgetting limit $\gamma \to 1^-$.
When the unknown field is inferred dynamically via Bayesian maximum a posteriori updating with a $\mathrm{Beta}(\alpha,\alpha)$ prior, the model captures empirical cross-condition prediction curves through single-parameter ($\alpha$-only) transfer.
In the weak-constraint limit ($\lambda \to 0^+$), first-order perturbation analysis yields a closed-form threshold $\alpha_c(\gamma) = 1/\gamma - 1/2$ separating a unique gambler's-fallacy-to-hot-hand crossover ($\alpha > \alpha_c$) from immediate hot-hand over-inference ($\alpha \leq \alpha_c$), showing that finite memory decay ($\gamma < 1$) is required for the crossover within this model.
\end{abstract}

%%Graphical abstract
%\begin{graphicalabstract}
%\includegraphics{grabs}
%\end{graphicalabstract}

%%Research highlights
%\begin{highlights}
%\item Research highlight 1
%\item Research highlight 2
%\end{highlights}

%% Keywords

\end{frontmatter}

\section{Introduction}

Consider tossing a fair coin one hundred times.
Although every specific outcome sequence is strictly equiprobable, human intuition draws a sharp line between an irregular, balanced string and a pristine split of fifty heads followed by fifty tails.
This gap between objective probability and intuitive judgment defines the problem of subjective randomness: how observers infer whether a finite sample arose from an unstructured random source or a systematic process~\cite{falk1997making,nickerson2002production,bar1991perception,zhao2014perception,griffiths2018subjective}.

Behavioral economics and cognitive psychology attribute these judgments largely to the representativeness heuristic~\cite{kahneman1972subjective,tversky1971belief,tversky1974judgment}: people expect a sample to mirror the global balance and local irregularity of its generating process.
Because intuitive representativeness is insensitive to sample size, it gives rise to the \emph{law of small numbers}---the expectation that even short segments should closely reproduce asymptotic equilibrium proportions~\cite{tversky1971belief}.
Empirically, this expectation yields two seemingly opposite sequential prediction biases~\cite{oskarsson2009s,ayton2004hot,benjamin2019errors,rao2023predicting}.
Short streaks evoke a mean-reverting expectation---the \emph{gambler's fallacy}---in which observers anticipate an imminent reversal to restore local balance~\cite{falk1997making,hahn2009perceptions,sun2010gambler,chen2016decision}.
Yet once a streak persists long enough, intuition abruptly reverses into the \emph{hot-hand effect}, attributing the run to an underlying bias or momentum and predicting continuation~\cite{gilovich1985hot,oskarsson2009s,ayton2004hot,miller2018surprised}.

Existing formalizations capture complementary facets of these phenomena.
In behavioral economics, quasi-Bayesian models reproduce both the gambler's fallacy and the hot-hand effect by coupling Bayesian updating with phenomenological misspecified likelihoods, such as sampling without replacement from a periodically renewed finite urn~\cite{rabin2002inference} or Gaussian signals with exponentially decaying negative autocorrelation~\cite{rabin2010gambler}.
In computational cognitive science, Bayesian model selection based on algorithmic complexity explains why compressible patterns are rejected as nonrandom~\cite{chater2003simplicity,griffiths2003algorithmic,gauvrit2014algorithmic}, but does not directly explain the history-dependent pull toward alternation in sequential prediction.
A minimal physical formulation that derives negative recency from a finite-size approximation principle, handles bounded binary outcomes and asymmetric base rates natively, and analytically characterizes the crossover from mean reversion to trend continuation remains lacking.

In this paper, we propose that sequential prediction biases under the law of small numbers stem from a simple statistical-mechanical approximation error---\emph{premature thermodynamic limits}: a bounded observer imposes the asymptotic equilibrium mean onto finite memory windows, inducing an effective antiferromagnetic penalty against local deviations.
Mapping binary outcomes onto a one-dimensional spin chain, we briefly use real-space renormalization group (RG) coarse-graining~\cite{kadanoff1966scaling,wilson1975renormalization,fisher1998renormalization} as a conceptual heuristic motivating this constraint~\cite{bradde2017pca,koch2018mutual,gordon2021relevance,kline2022gaussian,friston2010free,meshulam2019coarse,lieder2020resource}, and develop a minimal Kac-type antiferromagnetic model with exponentially decaying memory that accounts for the gambler's fallacy, game-design pseudo-randomness, and the hot-hand cognitive crossover within one framework.

The paper is organized as follows.
Section~\ref{sec:premature} outlines the coarse-graining heuristic and introduces the Kac-type Hamiltonian formalizing premature thermodynamic limits.
Section~\ref{sec:small_number} casts this Hamiltonian into a causal sequential prediction protocol under a fixed external field, accounting for the gambler's fallacy, fitting empirical reversal judgments~\cite{benjamin2017biased}, and recovering game-design pseudo-random distributions in the non-forgetting limit.
Section~\ref{sec:crossover} couples the causal likelihood to Bayesian maximum a posteriori (MAP) inference of an unknown bias field, reproduces empirical cross-condition prediction curves~\cite{rao2023predicting}, analytically derives a weak-constraint crossover boundary, and shows that finite memory decay is required for the crossover within this model.
Section~\ref{sec:con} summarizes our findings and discusses resource-rational interpretations, generalizations, and testable predictions.

\section{RG interpretation and premature thermodynamic limits}
\label{sec:premature}
\begin{figure}[t]
    \centering

    \begin{minipage}[c]{0.45\textwidth}
        \centering
        \begin{subfigure}{\linewidth}
            \centering
            \includegraphics[width=\linewidth]{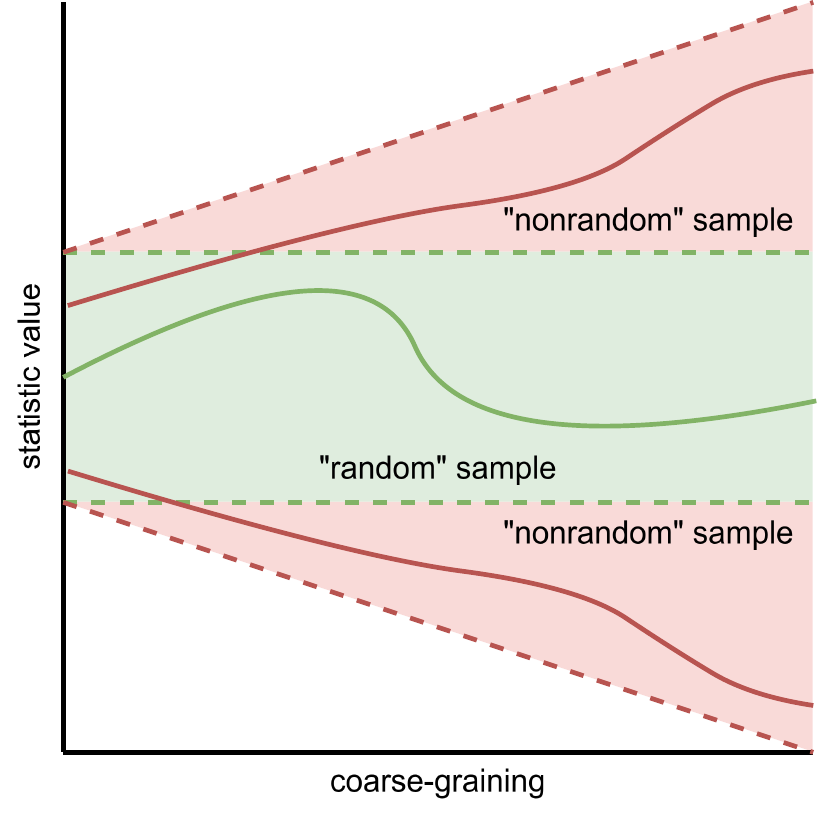}
            \caption{}
            \label{fig:ill}
        \end{subfigure}
    \end{minipage}
    \hfill
    \begin{minipage}[c]{0.5\textwidth}
        \centering

        \begin{subfigure}{\linewidth}
            \centering
            \includegraphics[width=\linewidth]{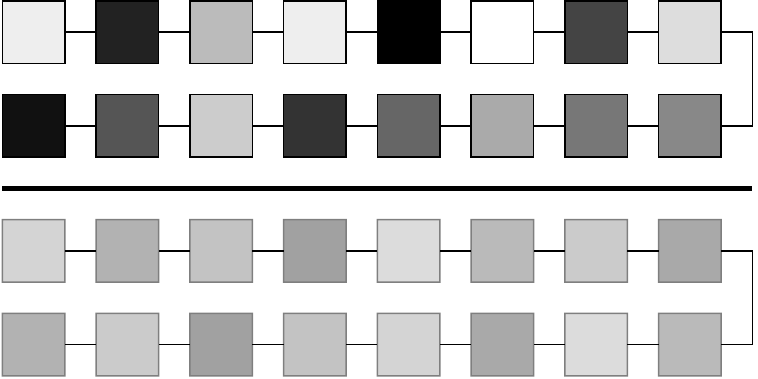}
            \caption{}
            \label{fig:block}
        \end{subfigure}

        \par\medskip

        \begin{subfigure}{\linewidth}
            \centering
            \includegraphics[width=\linewidth]{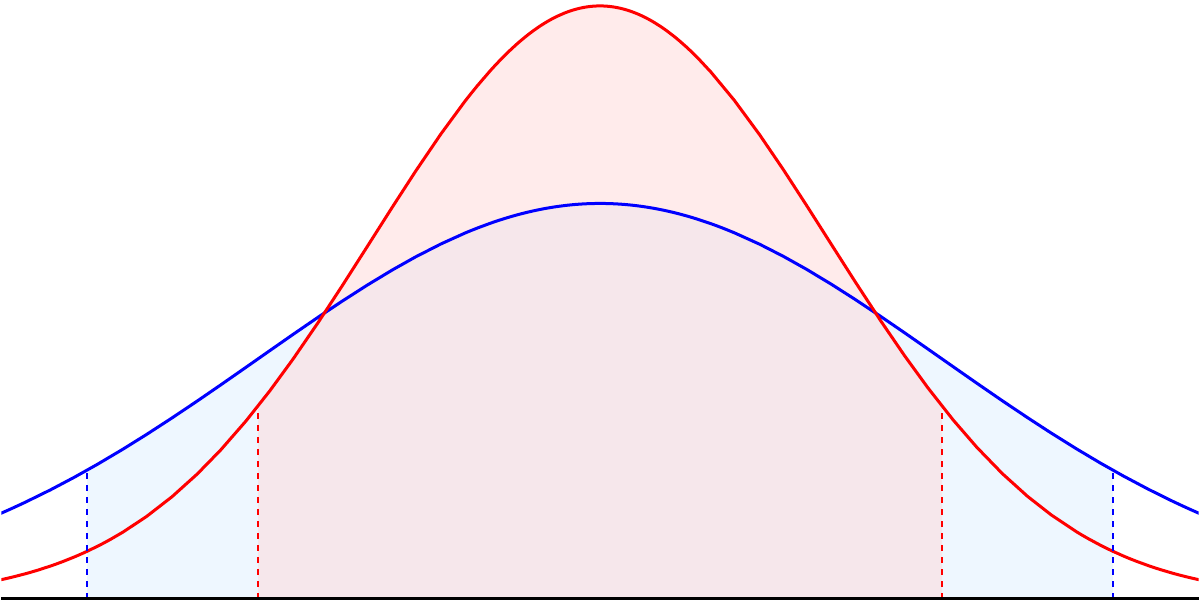}
            \caption{}
            \label{fig:dist}
        \end{subfigure}
    \end{minipage}

    \caption
    {
        (a) Illustration of ``random'' sample and ``nonrandom'' sample under coarse-graining.
        (b) Schematic comparison of coarse-grained block values (grayscale shading) for a true random sequence (top, broad block-to-block variation) versus a prematurely constrained sequence (bottom, suppressed variation near the asymptotic mean).
        (c) Corresponding block-variable distributions and typical fluctuation envelopes (shaded areas between vertical dashed lines) for the rational Gaussian baseline (blue) and the variance-compressed subjective model under a premature thermodynamic limit (red).
    }
\end{figure}

As a conceptual heuristic for subjective randomness, we map $N$ binary coin tosses onto a one-dimensional spin chain $\mathbf{s} = (s_1, \dots, s_N)$ with $s_i \in \{+1, -1\}$ ($+1$ for heads, $-1$ for tails), where a fair, memoryless coin corresponds to independent, identically distributed (i.i.d.) spins ($H_0 = 0$).
Viewing intuitive pattern perception through Kadanoff's real-space renormalization group (RG)~\cite{kadanoff1966scaling,wilson1975renormalization,fisher1998renormalization}, grouping the chain into $N_b = N/b$ contiguous blocks of size $b > 1$ defines the diffusively rescaled block variables
\begin{equation}
    S_I^{(b)} = \frac{1}{\sqrt{b}} \sum_{i=(I-1)b+1}^{Ib} s_i, \qquad I = 1, \dots, N_b.
    \label{eq:block_spin}
\end{equation}
For i.i.d.\ spins, the $n$-th block cumulant scales as $\kappa_n(b) = b^{1-n/2}\kappa_n(1)$, flowing to the Gaussian fixed point as $b \to \infty$~\cite{jona1975renormalization,jona2001renormalization}: a uniform bias ($n=1$) is relevant, variance ($n=2$) is marginal, and higher cumulants ($n \ge 3$) are irrelevant.
Coarse-graining thus offers a multi-scale interpretation of the representativeness heuristic~\cite{kahneman1972subjective,koch2018mutual,gordon2021relevance,kline2022gaussian,lieder2020resource} and cognitive chunking~\cite{kareev2000seven} (\autoref{fig:ill}): typical jumbled strings flow toward the Gaussian benchmark (and erratic, site-specific overfitting fields~\cite{imry1975random,binder1986spin} cancel within blocks as irrelevant perturbations, echoing Occam's razor and algorithmic-complexity accounts~\cite{rissanen1978modeling,balasubramanian1997statistical,chater2003simplicity,griffiths2003algorithmic,gauvrit2014algorithmic,machta2013parameter}), whereas coherent structures, such as a split sequence (linearly growing variance), uniform bias ($\propto \sqrt{b}$), or strict alternation (vanishing variance), escape the Gaussian basin and signal nonrandomness~\cite{griffiths2018subjective}.
Crucially, whereas an unbiased observer accommodates diffusive $O(b^{-1/2})$ fluctuations in window means, the law of small numbers~\cite{tversky1971belief} and sequential biases such as the gambler's fallacy~\cite{rabin2002inference,oskarsson2009s} arise from a premature thermodynamic limit: imposing asymptotic equilibrium constraints onto finite windows and systematically underestimating finite-size fluctuations.

To formalize this mechanism for a memoryless, potentially biased binary process with head probability $P_0$, each spin $s \in \{+1, -1\}$ follows 
\begin{equation}
p_0(s) = P_0\,\delta(s - 1) + (1 - P_0)\,\delta(s + 1),
\end{equation}
corresponding at unit temperature ($k_B T = 1$) to a uniform external field
\begin{equation}
    h = \frac{1}{2}\ln\frac{P_0}{1 - P_0}
\end{equation} and asymptotic magnetization $\langle s \rangle_0 = 2P_0 - 1 = \tanh h$.
Prematurely enforcing this thermodynamic-limit mean on a finite sample of size $N$ introduces a quadratic penalty in the effective Hamiltonian:
\begin{equation}
    H(\mathbf{s}) = -h\sum_{i=1}^N s_i + \frac{\kappa N}{2}\left(\frac{1}{N}\sum_{i=1}^N s_i - \tanh h\right)^2
    = \frac{\kappa}{2N}\sum_{i=1}^N\sum_{j=1}^N s_i s_j - (h + \kappa\tanh h)\sum_{i=1}^N s_i + \mathrm{const.},
    \label{eq:cw_premature}
\end{equation}
where $\kappa > 0$ quantifies the constraint stiffness.
Besides shifting the bare field to $h + \kappa\tanh h$, this penalty induces a fictitious Curie--Weiss antiferromagnetic coupling ($\kappa/N > 0$) against finite-sample deviations from $\tanh h$.

Because a fixed horizon $N$ with uniform weighting is unnatural for open-ended streaming tasks under bounded working memory~\cite{hahn2009perceptions,lieder2020resource}, we replace $\kappa/N$ with an exponentially decaying memory kernel $\lambda\gamma^{|i-j|}$ ($\lambda > 0$, $\gamma \in (0, 1)$), which defines a memory timescale $\tau = -1/\ln\gamma$ and effective window $(1 - \gamma)^{-1}$.
This yields a one-dimensional Kac-type antiferromagnetic Hamiltonian~\cite{kac1963van,lebowitz1966rigorous}:
\begin{equation}
    H_{\mathrm{Kac}}(\mathbf{s}_{1:t} \mid h) = -h\sum_{i=1}^t s_i + \frac{\lambda}{2}\sum_{i=1}^t\sum_{j=1}^t \gamma^{|i-j|}(s_i - \tanh h)(s_j - \tanh h),
    \label{eq:h_kac}
\end{equation}
which recovers Eq.~\eqref{eq:cw_premature} in the Kac limit $\gamma \to 1^-$ (with $\lambda = \kappa/N$), while restoring extensive scaling for $\gamma < 1$ and suppressing runs across windows of width $\sim \tau$.

To illustrate heuristically how $H_{\mathrm{Kac}}$ distorts fluctuations across scales, we introduce centered variables $\xi_i := s_i - \tanh h$ (zero mean and bare variance $\sigma_0^2 = \sech^2 h$ under $H_0$).
Using $s_i^2 = 1$, the diagonal ($i = j$) terms satisfy $\xi_i^2 = \sech^2 h - 2\tanh h\,\xi_i$, separating Eq.~\eqref{eq:h_kac} into a shifted single-site field $h + \lambda\tanh h$ (with reduced bare variance $\sigma_1^2 := \sech^2(h + \lambda\tanh h) \le \sigma_0^2$) and off-diagonal couplings $\frac{\lambda}{2}\sum_{i \neq j}\gamma^{|i-j|}\xi_i\xi_j$.
Projecting the perturbation $\Delta H_{\mathrm{Kac}} := H_{\mathrm{Kac}} - H_0$ onto centered block modes $\Xi_I^{(b)} := b^{-1/2}\sum_{i \in I}\xi_i$ analogous to Eq.~\eqref{eq:block_spin}~\cite{cardy1996scaling} gives the heuristic effective block perturbation
\begin{equation}
    \Delta H_{\mathrm{eff}}^{(b)}\!\left(\{\Xi_I^{(b)}\}\right) = -h_{\mathrm{shift}}(b)\sum_I \Xi_I^{(b)} + \frac{1}{2}\lambda_{\mathrm{eff}}(b)\sum_I \left(\Xi_I^{(b)}\right)^2 + \frac{1}{2}\sum_{I \neq J}\lambda_{\mathrm{inter}}(b)\left(\gamma^b\right)^{|I-J|-1} \Xi_I^{(b)} \Xi_J^{(b)},
    \label{eq:h_kac_rg}
\end{equation}
with
\begin{align}
    h_{\mathrm{shift}}(b) &= \sqrt{b}\lambda\tanh h,\\
    \lambda_{\mathrm{inter}}(b) &= \frac{\lambda\gamma}{b}\left(\frac{1-\gamma^b}{1-\gamma}\right)^2,\\
    \lambda_{\mathrm{eff}}(b) &= \frac{2\lambda\gamma}{1-\gamma}\left[1 - \frac{1-\gamma^b}{b(1-\gamma)}\right].
    \label{eq:lambda_eff_b}
\end{align}

Equations~\eqref{eq:h_kac_rg} and~\eqref{eq:lambda_eff_b} highlight a scale-dependent shift across the memory length $\tau = -1/\ln\gamma$~\cite{fisher1972critical}, contrasting with the rational limit ($\lambda = 0$) that sits on the Gaussian fixed point $\mathcal{N}(0, \sech^2 h)$ with diffusive $O(b^{-1/2})$ block-average fluctuations.
On short, sub-memory scales ($1 \ll b \ll \tau$, or as $\gamma \to 1^-$), $\lambda_{\mathrm{eff}}(b) \simeq \lambda(b - 1) \propto b^{+1}$ acts as a strongly relevant antiferromagnetic penalty that suppresses local runs and block-to-block variation around $\tanh h$ (\autoref{fig:block}), driving the strict $\tau \to \infty$ limit toward a hyperuniform-like, zero-variance state~\cite{torquato2018hyperuniform}.
On long, super-memory scales ($b \gg \tau$ for $\gamma < 1$), inter-block couplings decay ($\gamma^b \to 0$, $\lambda_{\mathrm{inter}}(b) \sim O(b^{-1})$) and $\lambda_{\mathrm{eff}}(b)$ saturates to a marginal plateau $\lambda_\infty = 2\lambda\gamma/(1-\gamma)$, restoring Gaussian scaling with a strictly compressed effective variance
\begin{equation}
    \sigma_{\mathrm{eff}}^2 \approx \frac{\sigma_1^2}{1 + \lambda_\infty \sigma_1^2} = \frac{\sech^2(h + \lambda\tanh h)}{1 + \frac{2\lambda\gamma}{1-\gamma}\sech^2(h + \lambda\tanh h)} < \sech^2 h = \sigma_0^2,
    \label{eq:sigma_eff_kac}
\end{equation}
accompanied for $h \neq 0$ by the self-induced bias shift $h_{\mathrm{shift}}(b) \propto \sqrt{b}\,\lambda\tanh h$, so ordinary random streaks still appear anomalously extreme (\autoref{fig:dist}).

This static coarse-graining picture directly foreshadows the sequential biases and cognitive crossover derived in the following sections.
When the underlying bias $h$ is fixed (Section~\ref{sec:small_number}), short-scale antiferromagnetic suppression translates into persistent mean-reverting expectations---the gambler's fallacy.
When $h$ is instead inferred dynamically from an unfolding streak (Section~\ref{sec:crossover}), the same memory timescale $\tau$ governs a competition between local mean reversion and global anomaly detection: while the short-scale restoring pull initially produces the gambler's fallacy, its saturation beyond $\tau$ allows the cumulative likelihood penalty from long-scale variance compression to dominate, driving posterior over-inference of $h$ (the hot-hand effect) and yielding a cognitive crossover.
Conversely, because the non-forgetting limit ($\gamma \to 1^-$) never exits the sub-memory regime, it removes the saturation required to switch from negative to positive recency, illuminating why finite memory decay ($\gamma < 1$) is required for the crossover within this model.

\section{Statistical mechanical interpretation of the law of small numbers}
\label{sec:small_number}
While the preceding coarse-graining heuristic illustrates the static, multi-scale distortion induced by $H_{\mathrm{Kac}}$ in Eq.~\eqref{eq:h_kac}, our quantitative focus in the remainder of this paper is on sequential next-outcome prediction rather than sequence-level randomness rating, which requires specifying a causal observation protocol.
Unlike the rational i.i.d.\ baseline ($\lambda = 0$), where the joint distribution factorizes regardless of how data are presented, the fictitious antiferromagnetic couplings ($\lambda > 0$) break factorization and make the observer's subjective likelihood depend on how outcomes are received.
In the prototypical contexts of the law of small numbers and stochastic game mechanics (such as critical hits or gacha draws), observations arrive sequentially with an unknown horizon; past outcomes $\mathbf{s}_{1:t-1}$ are already realized and frozen, whereas future outcomes have not yet occurred.
Treating Eq.~\eqref{eq:h_kac} as a static undirected equilibrium ensemble over a fixed length $t$ would allow later outcomes to retroactively reweight earlier ones, violating temporal causality and sequential consistency across growing $t$.
Accordingly, we adopt a causal sequential protocol in which the realized history $\mathbf{s}_{1:t-1}$ is held fixed and the premature thermodynamic-limit constraint is evaluated iteratively at the observation frontier $t$.
Introducing the exponentially weighted cumulative deviation (a leaky-integrator memory trace~\cite{usher2001time})
\begin{equation}
    \Delta_{t-1} := \sum_{j=1}^{t-1} \gamma^{t-1-j}(s_j - \tanh h), \qquad \Delta_0 = 0,
    \label{eq:leaky_mem}
\end{equation}
which updates via the scalar recursion $\Delta_t = \gamma\Delta_{t-1} + (s_t - \tanh h)$, we isolate the $s_t$-dependent frontier increment $H_{\mathrm{Kac}}(\mathbf{s}_{1:t}\mid h) - H_{\mathrm{Kac}}(\mathbf{s}_{1:t-1}\mid h)$ and complete the square, dropping $s_t$-independent history terms, to obtain the single-step conditional Hamiltonian:
\begin{align}
    H_t(s_t \mid \mathbf{s}_{1:t-1}, h) &= -h s_t + \frac{\lambda}{2}\left(\gamma\Delta_{t-1} + s_t - \tanh h\right)^2 \notag\\
    &= -h_{\mathrm{eff}}(t\mid h)\, s_t + \mathrm{const.},
    \label{eq:h_step}
\end{align}
where $s_t^2 = 1$ yields the effective local field
\begin{equation}
    h_{\mathrm{eff}}(t\mid h) = h - \lambda\left(\gamma\Delta_{t-1} - \tanh h\right).
    \label{eq:h_eff}
\end{equation}

Equation~\eqref{eq:h_step} yields a single-step transition probability and, by the chain rule, a strictly causal joint likelihood for the observed sequence:
\begin{align}
    P(s_t \mid \mathbf{s}_{1:t-1}, h) &= \frac{\exp[h_{\mathrm{eff}}(t\mid h)\, s_t]}{2\cosh h_{\mathrm{eff}}(t\mid h)}, \label{eq:update_P}\\
    P(\mathbf{s}_{1:t} \mid h) &= \prod_{k=1}^t P(s_k \mid \mathbf{s}_{1:k-1}, h).
    \label{eq:causal_prob}
\end{align}
While identical to the Kac Hamiltonian~\eqref{eq:h_kac} in single-step frontier prediction, this sequential formulation requires only a single scalar memory state $\Delta_{t-1}$ and guarantees exact step-by-step normalization without future-to-past leakage.
Structurally, the exponentially decaying negative feedback in Eqs.~\eqref{eq:leaky_mem} and~\eqref{eq:h_eff} serves as a discrete-binary counterpart to the continuous linear-Gaussian model of Rabin and Vayanos~\cite{rabin2010gambler} (with $\lambda$ and $\gamma$ playing roles analogous to their gambler's-fallacy strength and memory-decay parameter), while avoiding the artificial periodic urn resets of Ref.~\cite{rabin2002inference}.
Here, however, the negative feedback is not postulated directly as a noise process.
It derives from the premature thermodynamic-limit penalty $H_{\mathrm{Kac}}$ and thus connects directly to the multi-scale variance-compression picture of Section~\ref{sec:premature}.
Moreover, unlike linear-Gaussian signals, the logistic spin formulation in Eq.~\eqref{eq:update_P} natively enforces bounded probabilities $P(s_t \mid \mathbf{s}_{1:t-1}, h) \in (0, 1)$ and handles asymmetric base rates $P_0 \neq 1/2$ through the self-term shift $\lambda\tanh h$, allowing direct fits to binary reversal data, recovery of rare-event game-design pseudo-random distributions below, and a closed-form weak-constraint crossover threshold in Section~\ref{sec:crossover}.

Consider a fixed $P_0$ and a sequence $\mathbf{s}_{1:t}$ that all the elements are $-1$.
The cumulative deviation $\Delta_t = -2P_0 (1-\gamma^t)/(1-\gamma)$ with this sequence, and the subjective probability for $s_{t+1}=+1$ becomes
\begin{equation}
    P(s_{t+1}=+1 \mid \mathbf{s}_{1:t}=-1, h) = \frac{P_0}{P_0+(1-P_0)\exp\left[2\lambda \left(1-2P_0\frac{1-\gamma^{t+1}}{1-\gamma}\right)\right]}.\label{eq:pnext}
\end{equation}
This subjective probability can explain the gambler's fallacy.
For $P_0 = 1/2$ ($h=0$), it is easy to find the subjective reversal probability $P_{\rm flip}$ when observing $\mathbf{s}_{1:t}=+1$ or $\mathbf{s}_{1:t}=-1$:
\begin{align}
    P_{\rm flip}&:=P(s_{t+1}=+1 \mid \mathbf{s}_{1:t}=-1, 0) =P(s_{t+1}=-1 \mid \mathbf{s}_{1:t}=+1, 0)\notag\\
    &= \frac{1}{1+\exp\left(-2\lambda \gamma \frac{1-\gamma^{t}}{1-\gamma}\right)} > \frac{1}{2} = P_0,\label{eq:pflip}
\end{align}
which means that one may overestimate the probability of the flipping of a fair coin in the next time.
\begin{figure}
    \centering
    \begin{subfigure}{0.32\textwidth}
        \includegraphics[width=\textwidth]{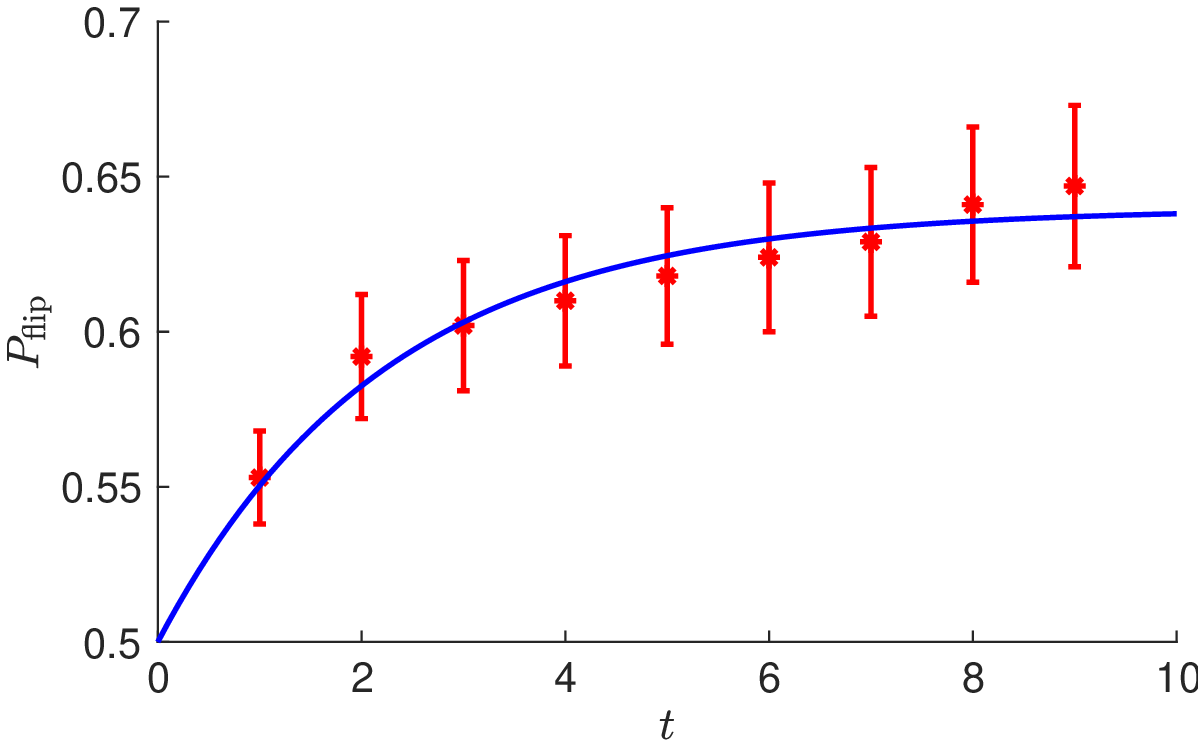}
        \caption{$\lambda \approx 0.16$, $\gamma \approx 0.65$}
    \end{subfigure}
    \hfill
    \begin{subfigure}{0.32\textwidth}
        \includegraphics[width=\textwidth]{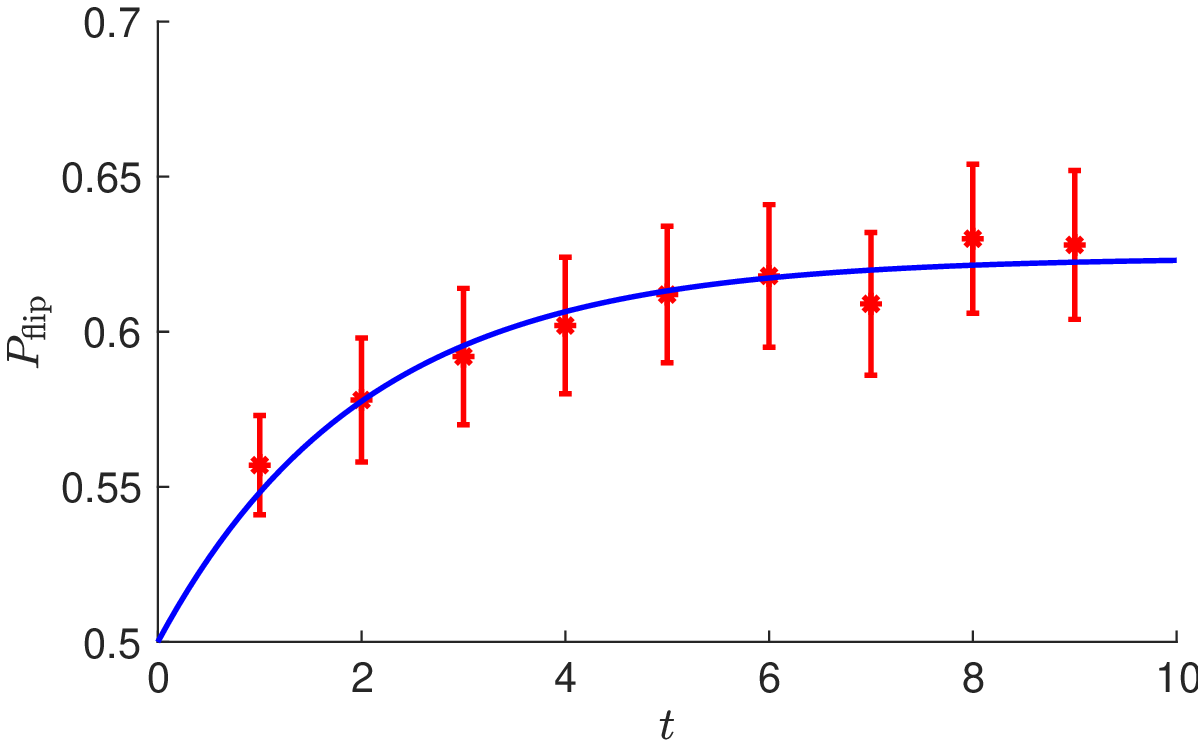}
        \caption{$\lambda \approx 0.16$, $\gamma \approx 0.62$}
    \end{subfigure}
    \hfill
    \begin{subfigure}{0.32\textwidth}
        \includegraphics[width=\textwidth]{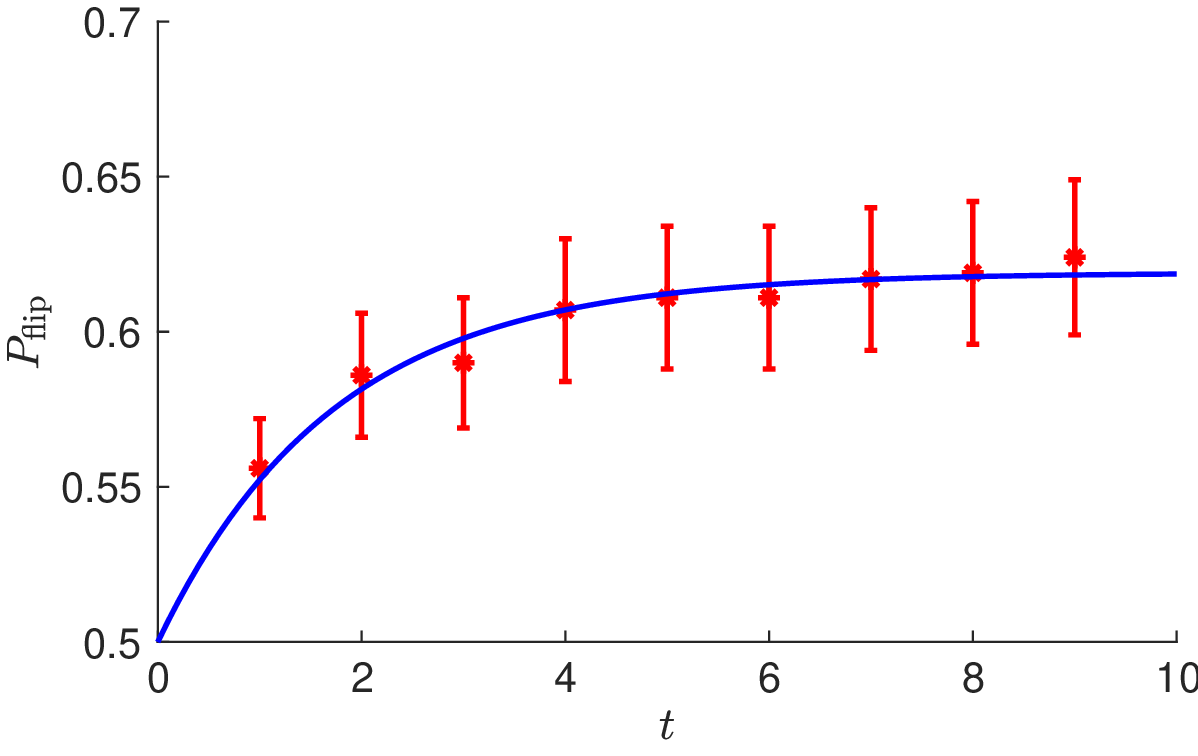}
        \caption{$\lambda \approx 0.18$, $\gamma \approx 0.57$}
    \end{subfigure}
    \caption{
        $P_{\rm flip}$ \textrm{v.s.} $t$ with fitted $\lambda$ and $\gamma$.
        Subfigures (a) -- (c) applied data of line (a)--(c) in \autoref{tab:pflip_data}, respectively.
    }
    \label{fig:pflip}
\end{figure}
In addition to the qualitative phenomena of the gambler's fallacy, some experiments also support the quantitative relationship in Eq.~\eqref{eq:pflip}.
Benjamin \textit{et al.} elicited probability judgments in three sets of experiments with the same groups of participants and different total length ($L = 10,\ 10^3,\ 10^6$), about whether an initial run of $n$ identical outcomes would continue in a fair-coin sequence, for $n=1,\ldots,9$~\cite{benjamin2017biased}.
Applying these data, we obtain the mean subjective reversal probability as~\autoref{tab:pflip_data}.
As \autoref{fig:pflip} shows, Eq.~\eqref{eq:pflip} with fitted parameters $\lambda$ and $\gamma$ also captures the quantitative behavior revealed in the experiment.

\begin{table}
    \centering
    \caption{$P_{\rm flip}$ (\%) obtained from~\cite{benjamin2017biased} with 95\% CI}
    \resizebox{\linewidth}{!}
    {
        \begin{tabular}{c|c|c|c|c|c|c|c|c|c}
            %\hline
            $t$ & 1 & 2 & 3 & 4 & 5 & 6 & 7 & 8 & 9 \\
            \hline
            (a) $L=10$ & $55.3\pm1.5$ & $59.2\pm2.0$ & $60.2\pm 2.1$ & $61.0\pm 2.1$ & $61.8\pm 2.2$ & $62.4\pm2.4$ & $62.9\pm 2.4$ & $64.1 \pm 2.5$ & $64.7\pm 2.6$\\
            (b) $L=10^3$ & $55.7\pm1.6$ & $57.8\pm 2.0$ & $59.5\pm 2.2$ & $60.2\pm 2.2$ & $61.2\pm 2.2$ & $61.8\pm 2.3$ & $60.9\pm 2.3$ & $63.0\pm 2.4$ & $62.8 \pm 2.4$\\
            (c) $L=10^6$ & $55.6\pm 1.6$ & $58.6\pm2.0$ & $59.0\pm 2.1$ & $60.7\pm2.3$ & $61.1\pm2.3$ & $61.1\pm2.3$ & $61.7\pm2.3$ & $61.9\pm2.3$ & $62.1\pm2.5$
            %\hline
        \end{tabular}
    }
    \label{tab:pflip_data}
\end{table}

Besides the gambler's fallacy, Eq.~\eqref{eq:pnext} is also analogous to the pseudo-random distribution in game design, when regarding the subjective probability as the trigger probability under the condition that missed for $t$ consecutive times.
In digital games, such history-dependent mechanics are widely used to suppress frustratingly long streaks of consecutive misses inherent to memoryless trials, dynamically raising the trigger probability after failures so that outcomes match players' intuitive sense of fairness without altering the nominal long-run rate~\cite{costikyan2013uncertainty,elias2012characteristics,zhang2021effect}.
Taking the non-forgetting limit $\gamma \to 1^-$ (at fixed $\lambda$, where $(1-\gamma^{t+1})/(1-\gamma) \to t+1$) so that all past history is completely recorded, Eq.~\eqref{eq:pnext} becomes
\begin{align}
    P(s_{t+1}=+1 \mid \mathbf{s}_{1:t}=-1, h) &= \frac{P_0}{P_0+(1-P_0)\exp\left[2\lambda \left(1-2P_0(t+1)\right)\right]}.\label{eq:ptrigger}
\end{align}
For a rare event $P_0 < 1/2$ in the game, we have $\exp\left[2\lambda \left(1-2P_0\right)\right]>1$.
Consequently, it shares the core structural features of the standard pseudo-random distribution used in game design.
First, the initial trigger probability at $t = 0$ is suppressed strictly below the nominal rate $P_0$, mirroring the lowered starting value in PRD that compensates for subsequent probability boosts.
Second, each consecutive miss increases the next-step trigger probability by a positive increment.
Third, the full sigmoidal form of Eq.~\eqref{eq:ptrigger} smoothly saturates toward unity as $t \to \infty$, naturally fulfilling the role of the soft pity or upper cutoff at $1$.

\section{Hot-hand effect and cognitive crossover}
\label{sec:crossover}
In the preceding section, we held the external field $h$ fixed, corresponding to situations in which the observer takes the underlying generative rate $P_0$ as known and immutable, such as a certified fair coin or a disclosed drop rate.
Under a fixed field, the premature thermodynamic-limit constraint generates purely mean-reverting expectations, reproducing the gambler's fallacy for any streak length, consistent with experimental evidence that persistent reversal biases arise primarily when an explicit, stationary base rate is known~\cite{rao2023predicting}.
In many real-world and experimental settings, however, the underlying bias is unknown and must be inferred on the fly from the unfolding sequence.
Under such parameter uncertainty, empirical studies across sports, financial decisions, and binary prediction tasks document a striking reversal in human expectations~\cite{gilovich1985hot,ayton2004hot,oskarsson2009s,miller2018surprised}.
While brief streaks still evoke a mean-reverting expectation of reversal (the gambler's fallacy), sufficiently prolonged streaks induce an abrupt shift toward trend continuation, known as the hot-hand effect~\cite{rabin2002inference,rabin2010gambler,benjamin2019errors}.
Observers abandon the assumption of local balance and instead attribute the sustained run to a genuine underlying bias, marking a qualitative cognitive crossover from negative to positive recency.

A central question in the literature is how the hot-hand effect differs from strictly rational Bayesian updating~\cite{burns2004randomness,offerman2004whats,asparouhova2009inference,rao2023predicting}.
When the underlying bias is uncertain, a rational Bayesian observer smoothly and monotonically shifts posterior weight toward continuation from the very first outcome~\cite{rabin2002inference,benjamin2019errors}.
Empirical and quasi-Bayesian studies show instead that human observers exhibit both initial mean-reverting expectations and subsequent over-inference once streaks persist, jumping more sharply to extreme bias beliefs than a rational Bayesian baseline~\cite{rabin2002inference,offerman2004whats,asparouhova2009inference,rabin2010gambler}.

We formalize this joint inference process by combining the causal joint likelihood, Eq.~\eqref{eq:causal_prob}, with Bayesian updating over a prior distribution of $h$, and quantitatively contrast the resulting predictive trajectory against the rational Bayesian benchmark.
Equation~\eqref{eq:causal_prob} gives the negative log-likelihood as
\begin{equation}
    \mathcal{F}(\mathbf{s}_{1:t} \mid h) := -\ln P(\mathbf{s}_{1:t} \mid h) = \sum_{i=1}^{t} \ln\left(1+e^{-2s_i h_{\rm eff}(i\mid h)}\right).
\end{equation}
We set the prior for $P_0$ as a $\mathrm{Beta}(\alpha,\alpha)$ distribution, corresponding to the prior
\begin{equation}
    P_{\rm prior}(h) \propto \left(\cosh h\right)^{-2\alpha},
\end{equation}
and the prior potential
\begin{equation}
    U_{\rm prior}(h) := -\ln P_{\rm prior}(h) = 2\alpha \ln\cosh h +\const,
\end{equation}
for the external field $h$.

The maximum a posteriori estimation (MAP) for $h$ corresponds to minimizing the effective potential~\cite{habeck2014bayesian} with respect to $h$:
\begin{align}
    \mathcal{V}(h \mid \mathbf{s}_{1:t}) := \mathcal{F}(\mathbf{s}_{1:t} \mid h) + U_{\rm prior}(h).
    \label{eq:V_map}
\end{align}

In this MAP formulation, the prior strength $\alpha$ governs the competition between local mean reversion ($\lambda, \gamma$) and belief updating about the unknown bias $h$, providing a direct framework to examine when hot-hand-like continuation expectations supersede the gambler's fallacy.
Before turning to an analytical characterization of the crossover, we test Eq.~\eqref{eq:V_map} quantitatively against the controlled binary-prediction experiments of Rao and Hastie~\cite{rao2023predicting}, who specifically investigated whether hot-hand continuation expectations arise from domain-specific heuristics or from prior-moderated belief updating across sequence generators and base-rate specifications.
Specifically, we analyze Studies~1A and~2A, in which independent participant groups drawn from the same subject pool viewed 18 sequentially revealed 8-outcome binary sequences
(sampled from 46 unique 8-bit stimuli: 22 target sequences ending in terminal streaks of length $\ell = 2,\dots,7$ and 24 filler sequences ending in a reversal, $\ell = 1$)
and reported continuous probability judgments ($0\text{--}100\%$) for the 9th outcome.
Within each study, participants were randomly assigned to one of three generator framings: a random mechanical bingo cage (\textit{bingo}), an intentional investment analyst (\textit{analyst}), or a publicly traded company's stock (\textit{stock}).
Study~1A provided no base-rate information (unknown $P_0$), whereas Study~2A explicitly specified a stationary $0.50$ base rate.
We focus on Studies~1A and~2A because their continuous probability scale maps directly onto Eq.~\eqref{eq:update_P}.

Because every trial records the exact 8-bit sequence $\mathbf{s}_{1:8} \in \{+1,-1\}^8$, we apply Eqs.~\eqref{eq:leaky_mem}--\eqref{eq:causal_prob} and Eq.~\eqref{eq:V_map} directly to each full 8-step history.
For each stimulus $\mathbf{s}_{1:8}$, we numerically minimize $\mathcal{V}(h \mid \mathbf{s}_{1:8})$ to obtain $\hat{h}_{\rm MAP}(\mathbf{s}_{1:8})$ and compute the predicted repetition probability $P_{\rm rep}(\mathbf{s}_{1:8}) = P(s_9 = s_8 \mid \mathbf{s}_{1:8}, \hat{h}_{\rm MAP})$ via Eq.~\eqref{eq:update_P}.
Treating $(\lambda, \gamma)$ as population-level cognitive parameters shared across the same task and subject pool, we adopt a two-stage calibration-and-transfer protocol.
First, we jointly fit $(\lambda, \gamma, \alpha)$ to Study~1A \textit{bingo} across all 46 unique sequences, yielding $\lambda = 0.299$, $\gamma = 0.371$, and $\alpha = 3.59$.
Second, holding $(\lambda, \gamma)$ fixed at these calibrated values, we fit only the single prior-strength parameter $\alpha$ independently to each of the remaining five conditions.

\begin{table}[t]
    \centering
    \caption{Calibration and single-parameter ($\alpha$-only) transfer fits of the exact finite-$\lambda$ MAP model to Studies~1A and~2A of Rao and Hastie~\cite{rao2023predicting}. After calibrating $(\lambda, \gamma, \alpha)$ on Study~1A \textit{bingo} ($\lambda = 0.299$, $\gamma = 0.371$) across all 46 unique 8-bit sequences, $(\lambda, \gamma)$ are held fixed and only $\alpha$ is fitted to the remaining five conditions. We report sequence-level errors across all 46 stimuli ($\mathrm{RMSE}_{\mathrm{seq}}$, $R^2_{\mathrm{seq}}$) and aggregated streak-length errors over $\ell = 1,\dots,7$ ($\mathrm{RMSE}_\ell$, $R^2_\ell$) alongside the mean empirical standard error $\overline{\mathrm{SE}}_\ell$.}
    \label{tab:rao_fit}
    \resizebox{\linewidth}{!}{
        \begin{tabular}{llcccc@{\hspace{0.4em}}c@{\hspace{0.4em}}ccc}
            \hline
            & & & & \multicolumn{2}{c}{All 46 sequences} & & \multicolumn{3}{c}{By streak length ($\ell = 1,\dots,7$)} \\
            \cline{5-6} \cline{8-10}
            \rule{0pt}{11pt}Study (Base rate) & Generator & $N$ & Fitted $\alpha$ & $\mathrm{RMSE}_{\mathrm{seq}}$ (\%) & $R^2_{\mathrm{seq}}$ & & $\mathrm{RMSE}_\ell$ (\%) & $\overline{\mathrm{SE}}_\ell$ (\%) & $R^2_\ell$ \\
            \hline
            Study 1A (Unknown) & \textit{bingo} (calib.) & 50 & 3.59 & 5.75 & 0.833 & & 1.95 & 3.30 & 0.969 \\
            Study 1A (Unknown) & \textit{analyst} & 50 & 1.96 & 7.39 & 0.798 & & 2.77 & 3.12 & 0.950 \\
            Study 1A (Unknown) & \textit{stock} & 44 & 0.70 & 8.98 & 0.757 & & 4.43 & 2.89 & 0.901 \\
            \hline
            Study 2A (Fixed 50\%) & \textit{bingo} & 56 & 279.9 & 7.69 & $-0.032^{\mathrm{a}}$ & & 2.41 & 3.08 & $-0.270^{\mathrm{a}}$ \\
            Study 2A (Fixed 50\%) & \textit{analyst} & 52 & 12.26 & 6.19 & 0.445 & & 3.08 & 3.11 & 0.700 \\
            Study 2A (Fixed 50\%) & \textit{stock} & 48 & 9.17 & 8.88 & 0.343 & & 4.55 & 3.42 & 0.703 \\
            \hline
        \end{tabular}
    }
    \vspace{4pt}
    \parbox{\linewidth}{\footnotesize $^{\mathrm{a}}$ In Study~2A \textit{bingo}, participants exhibit persistent mean-reverting judgments that remain nearly flat below $50\%$ across all streak lengths ($42.5\%\text{--}49.2\%$, population $\mathrm{SD} = 2.14\% < \overline{\mathrm{SE}}_\ell = 3.08\%$). Because the empirical variance denominator is very small, $R^2$ is slightly negative despite the model capturing the flat gambler's-fallacy profile accurately in absolute terms ($\mathrm{RMSE}_\ell = 2.41\% < \overline{\mathrm{SE}}_\ell$, with 5 of 7 streak means within $\pm 1\,\mathrm{SE}$ and 6 of 7 within $\pm 2\,\mathrm{SE}$).}
\end{table}

\autoref{tab:rao_fit} summarizes the calibration and transfer results.
With $(\lambda, \gamma)$ held fixed, varying only the prior strength $\alpha$ quantitatively reproduces the out-of-sample probability curves across all five transfer conditions, achieving $R^2_\ell = 0.90\text{--}0.95$ (and $R^2_{\mathrm{seq}} = 0.76\text{--}0.80$ across all 46 individual 8-bit sequences, including the 24 non-streak fillers) in Study~1A, and $\mathrm{RMSE}_\ell = 2.41\%\text{--}4.55\%$ (comparable to or smaller than the mean sampling error $\overline{\mathrm{SE}}_\ell$) in Study~2A.
Moreover, the fitted $\alpha$ exhibits a systematic double ordering that directly reflects the differing prior beliefs in fairness built into Rao and Hastie's experimental design~\cite{rao2023predicting}.
Within both studies, $\alpha_{\text{bingo}} > \alpha_{\text{analyst}} > \alpha_{\text{stock}}$: a rigid mechanical bingo cage anchors observers more strongly to a symmetric, stationary fairness prior than an intentional investment analyst or a financial market, where hidden skill or persistent trends are more readily suspected.
Across studies, explicitly disclosing a stationary $0.50$ base rate (Study~2A) strengthens this fairness anchor for every generator relative to the unknown-rate condition (Study~1A)---only partially anchoring \textit{analyst} and \textit{stock} ($\alpha \approx 9\text{--}12$), while driving the mechanical \textit{bingo} device toward the fixed-field limit ($\alpha \approx 280$) where persistent gambler's-fallacy expectations dominate.

These empirical fits demonstrate that prior-moderated MAP updating captures how observers shift between persistent reversal and strong streak-continuation expectations across domains and base-rate instructions, echoing Rao and Hastie's interpretation of hot-hand-like continuation as pragmatic belief updating~\cite{rao2023predicting}.
However, short 8-outcome sequences with unmeasured subjective priors do not directly separate genuine hot-hand over-inference (exceeding a rational Bayesian benchmark) from normative Bayesian updating, nor do they reveal the exact condition under which negative recency reverses into over-inference.
To analytically isolate this hot-hand effect and establish the conditions for the cognitive crossover, we now consider an idealized pure streak $\mathbf{s}_{1:t} = +1$, where the effective field becomes
\begin{equation}
    h_{\rm eff}(i\mid h) = h-\lambda\left[(1-\tanh h)N_{\rm eff}(i)-1\right],
\end{equation}
with the effective number $N_{\rm eff}(i) := (1-\gamma^i)/(1-\gamma)$.
The MAP equation gives a self-consistent form for $h$:
\begin{equation}
    F(h,\lambda) := -\frac{1}{2}\frac{\partial \mathcal{V}}{\partial h}(h \mid \mathbf{s}_{1:t} = +1) = \sum_{i=1}^{t} \frac{1+\lambda N_{\rm eff}(i) \sech^2 h}{1+\exp\left[2h_{\rm eff}(i\mid h)\right]} - \alpha \tanh h = 0, \label{eq:MAP}
\end{equation}
and defines a implicit function $h(\lambda)$.
$\lambda=0$ naturally provides the estimation of $h$ and $P_0$ under the rational Bayesian:
\begin{equation}
    h_B := h(0) = \frac{1}{2}\ln\frac{t+\alpha}{\alpha},\quad P_B := \left.P_0\right|_{\lambda=0} = \frac{t+\alpha}{t+2\alpha}.\label{eq:hb}
\end{equation}
With such baseline, we can define the hot-hand effect as the betting tendency of the next time, related to $h_{\rm eff}(t+1 \mid h)$, exceeding the rational Bayesian, while the gambler's fallacy corresponds to the underperformance.

Now we analytically show the hot-hand effect, together with the cognitive crossover from gambler's fallacy to hot-hand effect, under the limit of low constraint $\lambda \to 0$.
Under this limit, we can formalize the deviation between the next-time betting tendency and the rational Bayesian estimation, divided by the small but positive $\lambda$, as:
\begin{align}
    \delta(t) &:= \lim_{\lambda\to 0}\frac{h_{\rm eff}(t+1\mid h) - h_B}{\lambda} = \left.\frac{d h_{\rm eff}}{d\lambda}\right|_{\substack{t+1 \\ \lambda=0}} \notag\\
    &= \left.\frac{\partial h_{\rm eff}}{\partial h}\right|_{\substack{t+1 \\ h=h_B \\ \lambda=0}}\left.\frac{\partial h}{\partial \lambda}\right|_{\lambda=0} + \left.\frac{\partial h_{\rm eff}}{\partial \lambda}\right|_{\substack{t+1 \\ h=h_B \\ \lambda=0}}\notag\\
    &= \left.\frac{\partial h}{\partial \lambda}\right|_{\lambda=0} + 1-\frac{2\alpha}{t+2\alpha} N_{\rm eff}(t+1),
\end{align}
where
\begin{equation}
    \left.\frac{\partial h_{\rm eff}}{\partial h}\right|_{\substack{t+1 \\ h=h_B \\ \lambda=0}} = 1,\quad \left.\frac{\partial h_{\rm eff}}{\partial \lambda}\right|_{\substack{t+1 \\ h=h_B \\ \lambda=0}} = 1- (1-\tanh h_B) N_{\rm eff} = 1-\frac{2\alpha}{t+2\alpha} N_{\rm eff}(t+1).
\end{equation}
With the following partial derivatives at $\lambda=0$ and $h=h_B$,
\begin{align}
    \left.\frac{\partial F}{\partial h}\right|_{\substack{h=h_B \\ \lambda=0}} &= -\frac{t+2\alpha}{2}\sech^2 h_B,\\
    \left.\frac{\partial F}{\partial \lambda}\right|_{\substack{h=h_B \\ \lambda=0}} &= \frac{1}{2}\sum_{i=1}^{t} \frac{4e^{2h_B}\left[4N_{\rm eff}(i) - \left(1+e^{2h_B}\right)\right]}{\left(1+e^{2h_B}\right)^2}\notag\\
    &= \frac{1}{2}\sum_{i=1}^{t} \frac{4N_{\rm eff}(i) - \left(1+e^{2h_B}\right)}{\cosh^2 h_B \left(1+e^{2h_B}\right)}\notag\\
    &= \frac{t}{2}\sech^2 h_B \left(\frac{4\bar{N}_t}{1+e^{2h_B}}-1\right)\notag\\
    &= \frac{t}{2}\sech^2 h_B \left(\frac{4\alpha\bar{N}_t}{t+2\alpha}-1\right),
\end{align}
where we defined
\begin{equation}
    t\bar{N}_t := \sum_{i=1}^t N_{\rm eff}(i) = \frac{t - \gamma N_{\rm eff}(t)}{(1-\gamma)},\label{eq:barN}
\end{equation}
and applied Eq.~\eqref{eq:hb}, we can calculate the partial derivative of $h$ with respect to $\lambda$,
\begin{equation}
    \left.\frac{\partial h}{\partial \lambda}\right|_{\lambda=0} = -\left(\left.\frac{\partial F}{\partial \lambda}\right|_{\substack{h=h_B \\ \lambda=0}}\right)\left(\left.\frac{\partial F}{\partial h}\right|_{\substack{h=h_B \\ \lambda=0}}\right)^{-1} = \frac{t}{t+2\alpha}\left(\frac{4\alpha\bar{N}_t}{t+2\alpha}-1\right),
\end{equation}
and the deviation further reads
\begin{align}
    \delta(t) &= \frac{2\alpha}{t+2\alpha}\left[\frac{2t\bar{N}_t}{t+2\alpha}-N_{\rm eff}(t+1) + 1\right]\notag\\
    &= \frac{2\alpha}{t+2\alpha}\left[\frac{2t\bar{N}_t}{t+2\alpha}-\gamma N_{\rm eff}(t)\right].\label{eq:deviation}
\end{align}
Here, we applied the relation $N_{\rm eff}(t+1) - 1 = \gamma N_{\rm eff}(t)$ for the sum of the geometric progression.

Though
\begin{equation}
    \lim_{t\to+\infty}\delta(t)=0,
\end{equation}
implying the  convergence toward rational Bayesian in the long term, it is necessary to discuss how many times $\delta(t)$ changes its sign.
To this end, we introduce the auxiliary sequence
\begin{equation}
    B(t) := 2t\bar{N}_t - (t+2\alpha)\gamma N_{\rm eff}(t).
\end{equation}
Since $\delta(t) = 2\alpha(t+2\alpha)^{-2}B(t)$ with a strictly positive factor, $\delta(t)$ changes sign if and only if $B(t)$ does.
Applying $N_{\rm eff}(t+1) - 1 = \gamma N_{\rm eff}(t)$, $N_{\rm eff}(t+1)-N_{\rm eff}(t) = \gamma^{t}$, and $(t+1)\bar{N}_{t+1} - t\bar{N}_t = N_{\rm eff}(t+1)$, the first-order difference of $B(t)$ gives
\begin{align}
    D(t) &:= B(t+1) - B(t)\notag\\
    &= 2(t+1)\bar{N}_{t+1} - (t+1+2\alpha)\gamma N_{\rm eff}(t+1)-2t\bar{N}_t + (t+2\alpha)\gamma N_{\rm eff}(t)\notag\\
    &= 2N_{\rm eff}(t+1) - (t+2\alpha)\gamma^{t+1} - \gamma N_{\rm eff}(t+2) + 1\notag\\
    &= N_{\rm eff}(t+1) + 1 - (t+ 1+ 2\alpha)\gamma^{t+1},
\end{align}
while the second-order one gives a positive sequence,
\begin{align}
    D(t+1) - D(t) &= N_{\rm eff}(t+2) - (t+ 2+ 2\alpha)\gamma^{t+2} - N_{\rm eff}(t+1) + (t+ 1+ 2\alpha)\gamma^{t+1} \notag \\
    &= \gamma^{t+1}- (t+ 2+ 2\alpha)\gamma^{t+2}+ (t+ 1+ 2\alpha)\gamma^{t+1}\notag\\
    &= \gamma^{t+2}(1-\gamma)(t+2+2\alpha)>0,
\end{align}
yielding the strict convexity for $B(t)$.

Using Eq.~\eqref{eq:barN} and $N_{\rm eff}(t) < (1-\gamma)^{-1}$, we obtain the lower bound
\begin{equation}
    B(t) > \frac{(2-\gamma)t - 2\alpha\gamma}{1-\gamma} - \frac{2\gamma}{(1-\gamma)^2}.
\end{equation}
Since $2 - \gamma > 0$, the right-hand side diverges to $+\infty$ as $t \to +\infty$, and hence $B(t)$ diverges to $+\infty$.
Combined with the strict convexity of $B(t)$, whenever $B(1) < 0$, once $B(t)$ turns non-negative, its first difference $D(t)$ becomes strictly positive and stays positive thereafter.
Thus $B(t)$, and therefore $\delta(t)$, changes sign exactly once, establishing a unique weak-constraint crossover from the gambler's fallacy ($\delta < 0$) to the hot-hand effect ($\delta > 0$) under the condition
\begin{equation}
    \alpha > \frac{1}{\gamma} - \frac{1}{2},
\end{equation}
which follows directly from $B(1) = 2 - (1+2\alpha)\gamma < 0$.

On the other hand, if
\begin{equation}
    \alpha < \frac{1}{\gamma} - \frac{1}{2},
\end{equation}
strict convexity yields
\begin{align}
    D(t) \geq D(1) &> N_{\rm eff}(2) + 1 - \left(1+\frac{2}{\gamma}\right)\gamma^2 \notag\\
    &= (2+\gamma)(1-\gamma) > 0,
\end{align}
so $B(t)$ is strictly increasing for all $t \geq 1$, with
\begin{equation}
    B(t) \geq B(1) > 0.
\end{equation}

Consequently, the threshold,
\begin{equation}
    \alpha_c = \frac{1}{\gamma} - \frac{1}{2},
\end{equation}
sharply partitions the $(\gamma, \alpha)$ parameter space into two distinct regimes.
For $\alpha > \alpha_c(\gamma)$, $\delta(t)$ undergoes a single sign reversal from the gambler's fallacy to the hot-hand effect, whereas for $\alpha \leq \alpha_c(\gamma)$, no sign change occurs and the observer exhibits hot-hand over-inference from the outset.

The non-forgetting limit $\gamma \to 1^-$ shares the same critical boundary $\alpha_c(1) = 1/2$, yet exhibits qualitatively different dynamics.
In this limit, substituting $t\bar{N}_t = t(t+1)/2$ and $N_{\rm eff}(t+1) = t+1$ directly into Eq.~\eqref{eq:deviation} yields
\begin{equation}
    \delta(t) = \frac{2\alpha(1-2\alpha)t}{(t+2\alpha)^2}.
\end{equation}
The sign of $\delta(t)$ is fixed by $1 - 2\alpha$ and never reverses.
Thus, no cognitive crossover occurs in the absence of forgetting.
The observer remains strictly in the gambler's-fallacy regime ($\delta(t) < 0$) for all $t \geq 1$ when $\alpha > 1/2$, or strictly in the hot-hand regime ($\delta(t) > 0$) for all $t \geq 1$ when $\alpha < 1/2$ (while $\delta(t) \equiv 0$ identically at $\alpha = 1/2$).
\begin{figure}
    \centering

    \begin{minipage}[c]{0.33\textwidth}
        \centering
        \begin{subfigure}{\linewidth}
            \centering
            \includegraphics[width=\linewidth]{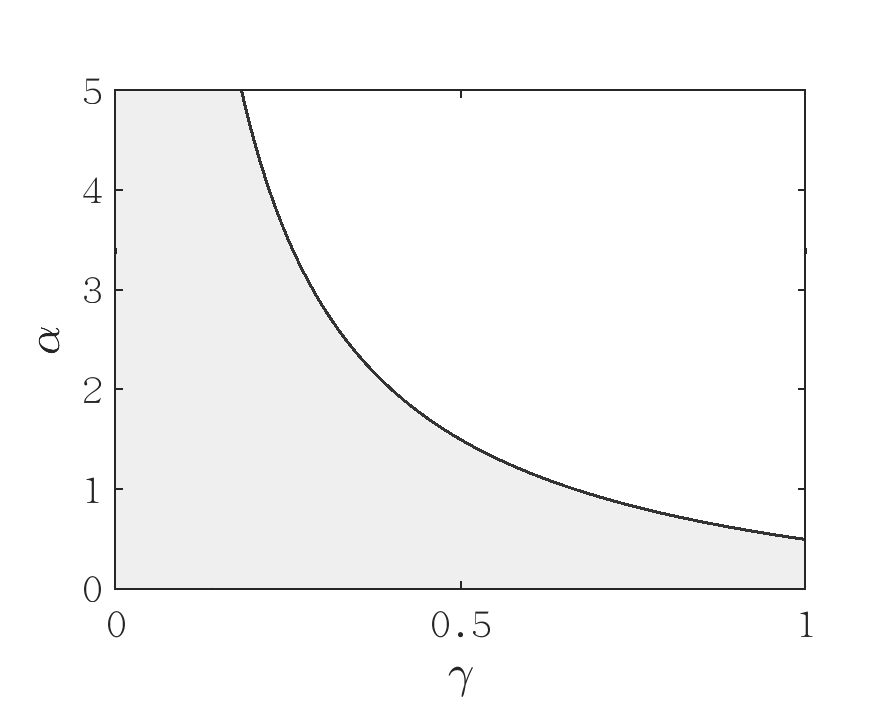}
            \caption{}
            \label{fig:a}
        \end{subfigure}
    \end{minipage}
    \hfill
    \begin{minipage}[c]{0.66\textwidth}
        \centering

        \begin{subfigure}{0.48\linewidth}
            \centering
            \includegraphics[width=\linewidth]{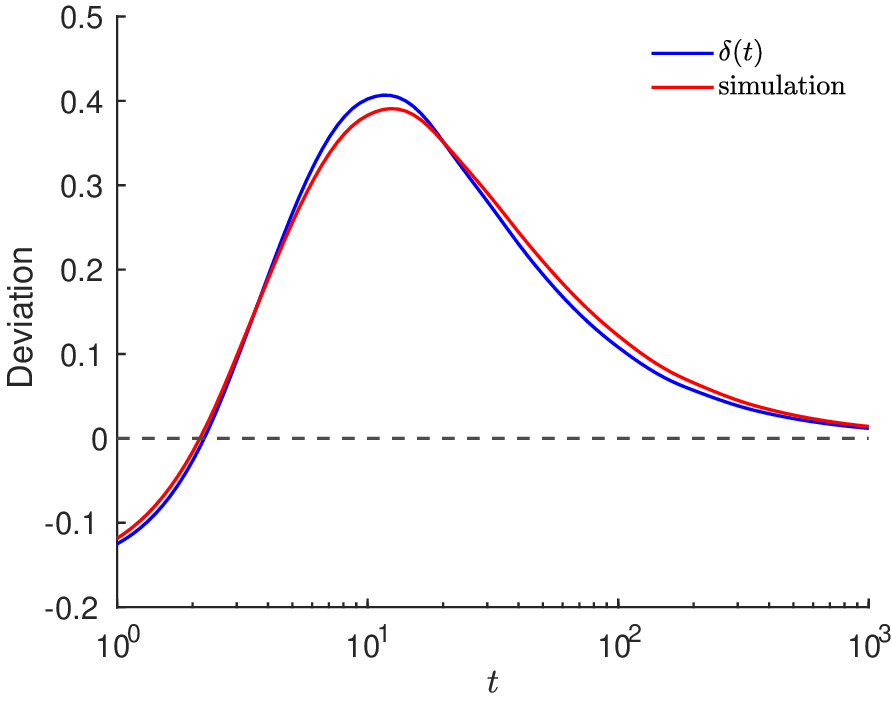}
            \caption{$\alpha = 3/2$, $\gamma = 2/3$}
            \label{fig:b}
        \end{subfigure}
        \hfill
        \begin{subfigure}{0.48\linewidth}
            \centering
            \includegraphics[width=\linewidth]{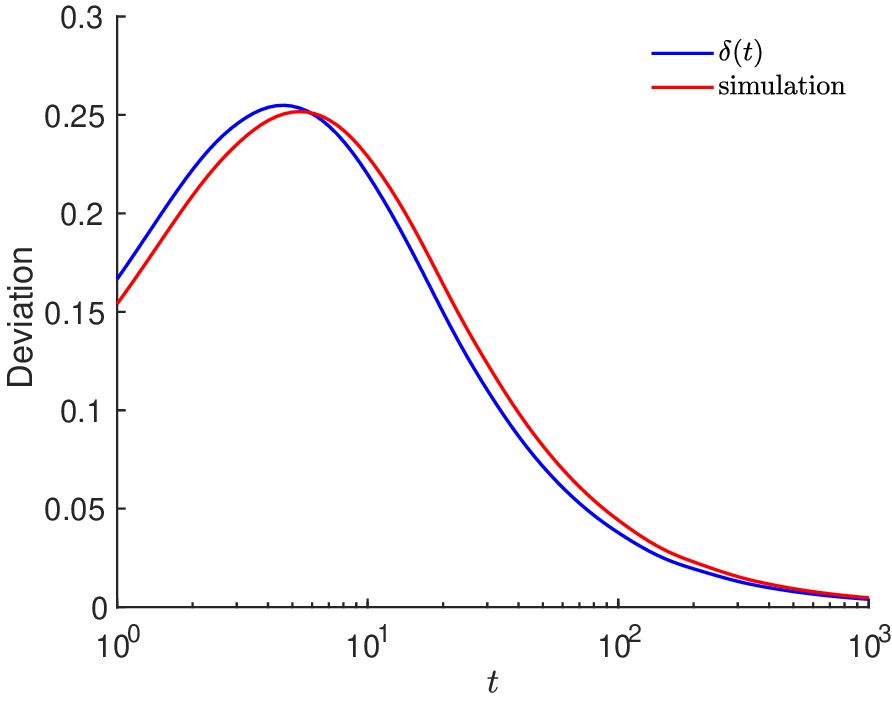}
            \caption{$\alpha = 1/2$, $\gamma = 2/3$}
            \label{fig:c}
        \end{subfigure}

        \par\medskip

        \begin{subfigure}{0.48\linewidth}
            \centering
            \includegraphics[width=\linewidth]{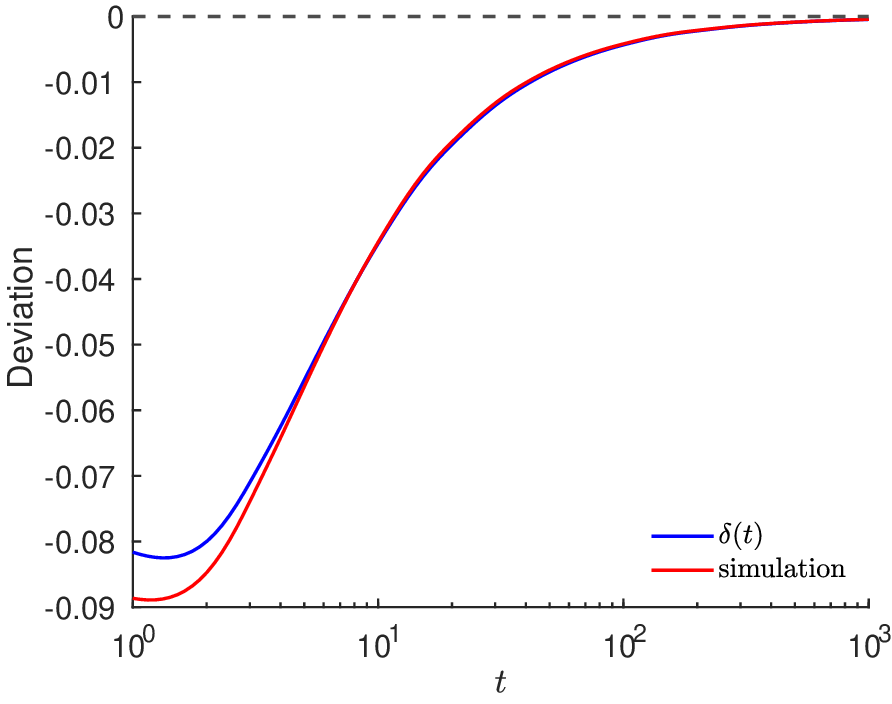}
            \caption{$\alpha = 2/3$, $\gamma = 1$}
            \label{fig:d}
        \end{subfigure}
        \hfill
        \begin{subfigure}{0.48\linewidth}
            \centering
            \includegraphics[width=\linewidth]{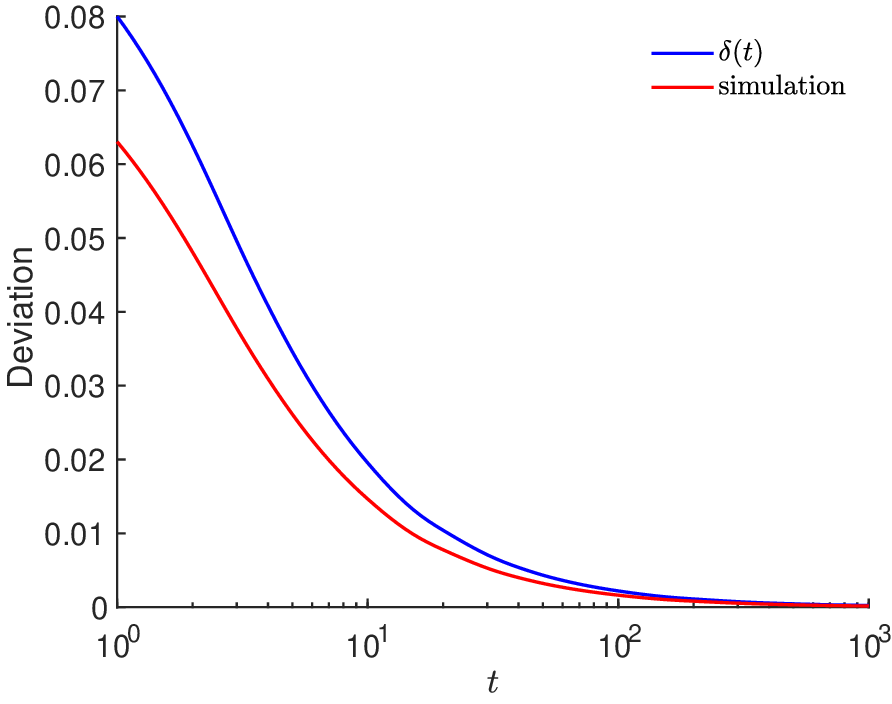}
            \caption{$\alpha = 1/3$, $\gamma = 1$}
            \label{fig:e}
        \end{subfigure}
    \end{minipage}

    \caption
    {
        (a) Threshold $\alpha_c$ for the low-constraint limit, above which the crossover from the gambler's fallacy to the hot-hand effect happens. 
        (b)--(e) $\delta(t)$ (blue line), together with the simulation of real deviation at $\lambda = 0.1$ (red line), under the parameters $(\gamma, \alpha) = (2/3, 3/2)$, $(2/3, 1/2)$, $(1,2/3)$, and $(1,1/3)$, respectively.
    }
    \label{fig:all}
\end{figure}

\autoref{fig:all} summarizes this crossover structure and compares the weak-constraint analytical predictions against direct numerical solutions of the MAP equation~\eqref{eq:MAP} at small finite constraint stiffness $\lambda = 0.1$.
In \autoref{fig:a}, the critical boundary $\alpha_c(\gamma)$ separates the $(\gamma, \alpha)$ plane into an upper crossover regime (white area) and a lower pure hot-hand regime (gray area).
Across all four representative parameter sets in Figs.~\ref{fig:b}--\ref{fig:e}, the finite-$\lambda$ simulation (red) tracks the low-constraint analytical curve $\delta(t)$ (blue) closely over three decades of $t$, in close agreement with both the predicted sign structure and the asymptotic decay back to rational Bayesian inference as $t \to \infty$.
Specifically, for finite memory ($\gamma = 2/3$), a strong fairness prior above the threshold ($\alpha = 3/2 > \alpha_c = 1$, \autoref{fig:b}) yields a clear cognitive crossover: the deviation starts negative at short streaks, crosses zero, and surges to a prominent positive hot-hand peak before relaxing toward zero.
By contrast, lowering the prior below the threshold ($\alpha = 1/2 < \alpha_c$, \autoref{fig:c}) eliminates the gambler's-fallacy altogether, producing hot-hand over-inference from the very first trial.
In the non-forgetting limit ($\gamma = 1$, Figs.~\ref{fig:d} and \ref{fig:e}), the crossover disappears entirely: the observer remains strictly in the gambler's-fallacy regime for $\alpha = 2/3 > 1/2$ or strictly in the hot-hand regime for $\alpha = 1/3 < 1/2$, indicating that finite memory decay is required within this model to generate the transition between the two biases.

Notably, the cognitive crossover in \autoref{fig:b}, and its sharp dependence on the prior strength $\alpha$ relative to $\alpha_c(\gamma)$, directly echoes key empirical and theoretical findings in behavioral economics and cognitive psychology.
First, the non-monotonic shift from short-streak mean reversion to pronounced long-streak over-inference reproduces the classic gambler's-fallacy-to-hot-hand reversal predicted by quasi-Bayesian models of the law of small numbers~\cite{rabin2002inference,rabin2010gambler} and documented experimentally against rational Bayesian baselines~\cite{offerman2004whats,asparouhova2009inference,benjamin2019errors}.
Second, the boundary in \autoref{fig:a} offers a parsimonious interpretation of the well-known domain dependence of sequential biases~\cite{ayton2004hot,burns2004randomness,oskarsson2009s}: in inanimate chance settings where observers hold a strong prior belief in fairness (large $\alpha > \alpha_c$, such as coins or roulette), expectations begin with the gambler's fallacy and reverse into hot-hand beliefs only after sustained runs (\autoref{fig:b}); whereas in human-skill domains where neutrality is weakly held and hidden ability or momentum is readily suspected (small $\alpha \leq \alpha_c$, such as sports shooting~\cite{gilovich1985hot,burns2004randomness}), expectations bypass the gambler's fallacy and display hot-hand over-inference immediately (\autoref{fig:c}).
This mechanism aligns closely with recent controlled experiments disentangling generator type from prior base-rate certainty~\cite{rao2023predicting}: when the base rate was uncertain or ambiguous, participants exhibited positive recency via belief updating across random mechanical devices, intentional human actors, and financial markets alike, whereas persistent gambler's-fallacy reversals emerged specifically for random mechanical devices with an explicit, fixed $0.50$ base rate.
Finally, the requirement of $\gamma < 1$ for the crossover within this model aligns naturally with bounded working-memory accounts of sequential judgment~\cite{kareev2000seven,usher2001time,hahn2009perceptions,lieder2020resource}, suggesting that leaky memory is not merely a cognitive limitation but a key dynamical ingredient coupling local mean-reversion with accelerated belief revision.

\section{Concluding remarks}
\label{sec:con}

In this paper, we formulated a minimal statistical-mechanical model of the law of small numbers and cognitive crossover based on premature thermodynamic limits.
Enforcing the asymptotic equilibrium mean onto finite memory windows induces a Kac-type antiferromagnetic Hamiltonian $H_{\mathrm{Kac}}$ with exponentially decaying memory $\gamma^{|i-j|}$, which suppresses short-scale fluctuations and compresses long-scale variance.
Under a causal sequential protocol with a fixed external field, $H_{\mathrm{Kac}}$ reproduces the gambler's fallacy, quantitatively fits empirical reversal judgments~\cite{benjamin2017biased}, and recovers game-design pseudo-random distributions~\cite{costikyan2013uncertainty,elias2012characteristics} in the non-forgetting limit $\gamma \to 1^-$.
Coupling the same causal likelihood to Bayesian MAP inference of an unknown bias field $h$ captures empirical cross-condition prediction curves via single-parameter ($\alpha$-only) transfer~\cite{rao2023predicting}.
In the weak-constraint limit, it yields the closed-form phase boundary $\alpha_c(\gamma) = 1/\gamma - 1/2$ separating a unique gambler's-fallacy-to-hot-hand crossover ($\alpha > \alpha_c$) from immediate hot-hand over-inference ($\alpha \leq \alpha_c$), showing that finite memory decay ($\gamma < 1$) is required for the crossover within this model.
Unlike phenomenological quasi-Bayesian models~\cite{rabin2002inference,rabin2010gambler}, this formulation derives negative recency directly from an equilibrium constraint, natively handles bounded binary probabilities and asymmetric base rates $P_0 \neq 1/2$, and identifies an explicit crossover threshold.

From the perspectives of bounded rationality~\cite{simon1955behavioral}, resource-rational cognition~\cite{lieder2020resource}, and free-energy inference~\cite{friston2010free}, premature thermodynamic limits offer a functional heuristic rather than a mere error.
Anchoring local expectations to an asymptotic prototype and compressing past outcomes into a scalar memory trace avoids tracking scale-dependent finite-size distributions~\cite{kareev2000seven,usher2001time,lieder2020resource}.
Moreover, in volatile environments with regime shifts~\cite{yu2005uncertainty,behrens2007learning}, the resulting variance compression ($\sigma_{\mathrm{eff}}^2 < \sigma_0^2$) acts as a heightened anomaly detector that accelerates belief revision when the true bias changes, at the cost of false-positive biases on strictly stationary i.i.d.\ streams.

Several scope boundaries and extensions merit future work.
Whereas our quantitative analyses target sequential next-outcome prediction, extending Eq.~\eqref{eq:h_kac} to sequence-level randomness ratings---where moderate over-alternation is preferred over strictly periodic or clustered strings---will require supplementing the mean penalty with additional invariants (such as nearest-neighbor correlations $\langle s_i s_{i+1}\rangle$) or Bayesian comparison against structured alternatives~\cite{griffiths2003algorithmic,griffiths2018subjective}, benchmarked against empirical rating datasets~\cite{falk1997making,griffiths2018subjective}.
The same construction also extends naturally to continuous observables, Potts-type multi-state sequences, full Bayesian posterior integration beyond MAP, and time-varying latent fields~\cite{yu2005uncertainty,rabin2010gambler}.

Finally, the model makes direct experimental predictions~\cite{offerman2004whats,asparouhova2009inference,benjamin2017biased,benjamin2019errors,rao2023predicting}: $(\lambda, \gamma)$ calibrated on fixed-rate reversal tasks constrain unknown-bias crossover curves without extra free parameters beyond $\alpha$; manipulating working-memory load or history visibility should tune $\gamma$ and shift $\alpha_c(\gamma)$, with full-history displays ($\gamma \to 1^-$) suppressing the crossover; and varying prior fairness beliefs via domain framing~\cite{ayton2004hot,burns2004randomness,oskarsson2009s} or base-rate disclosure~\cite{rao2023predicting} should move observers predictably across $\alpha_c(\gamma)$.
Embedding such agents into interacting collective systems may further bridge individual sequential biases with behavioral finance~\cite{barberis1998model,bouchaud2013crises} and human-centered stochastic game design.

\section*{Acknowledgements}
This work was supported by JST SPRING , Grant Number JPMJSP2108.

\bibliographystyle{elsarticle-num.bst}
\bibliography{ref}

\begin{thebibliography}{10}
\expandafter\ifx\csname url\endcsname\relax
  \def\url#1{\texttt{#1}}\fi
\expandafter\ifx\csname urlprefix\endcsname\relax\def\urlprefix{URL }\fi
\expandafter\ifx\csname href\endcsname\relax
  \def\href#1#2{#2} \def\path#1{#1}\fi

\bibitem{falk1997making}
R.~Falk, C.~Konold, Making sense of randomness: Implicit encoding as a basis for judgment., Psychol. Rev. 104~(2) (1997) 301.
\newblock \href {https://doi.org/10.1037/0033-295X.104.2.301} {\path{doi:10.1037/0033-295X.104.2.301}}.

\bibitem{nickerson2002production}
R.~S. Nickerson, The production and perception of randomness., Psychol. Rev. 109~(2) (2002) 330.
\newblock \href {https://doi.org/10.1037/0033-295X.109.2.330} {\path{doi:10.1037/0033-295X.109.2.330}}.

\bibitem{bar1991perception}
M.~Bar-Hillel, W.~A. Wagenaar, The perception of randomness, Adv. Appl. Math. 12~(4) (1991) 428--454.
\newblock \href {https://doi.org/10.1016/0196-8858(91)90029-I} {\path{doi:10.1016/0196-8858(91)90029-I}}.

\bibitem{zhao2014perception}
J.~Zhao, U.~Hahn, D.~Osherson, Perception and identification of random events, J. Exp. Psychol. Hum. Percept. Perform. 40~(4) (2014) 1358--1371.
\newblock \href {https://doi.org/10.1037/a0036816} {\path{doi:10.1037/a0036816}}.

\bibitem{griffiths2018subjective}
T.~L. Griffiths, D.~Daniels, J.~L. Austerweil, J.~B. Tenenbaum, Subjective randomness as statistical inference, Cogn. Psychol. 103 (2018) 85--109.
\newblock \href {https://doi.org/10.1016/j.cogpsych.2018.02.003} {\path{doi:10.1016/j.cogpsych.2018.02.003}}.

\bibitem{kahneman1972subjective}
D.~Kahneman, A.~Tversky, Subjective probability: A judgment of representativeness, Cogn. Psychol. 3~(3) (1972) 430--454.
\newblock \href {https://doi.org/10.1016/0010-0285(72)90016-3} {\path{doi:10.1016/0010-0285(72)90016-3}}.

\bibitem{tversky1971belief}
A.~Tversky, D.~Kahneman, Belief in the law of small numbers., Psychol. Bull. 76~(2) (1971) 105.
\newblock \href {https://doi.org/10.1037/h0031322} {\path{doi:10.1037/h0031322}}.

\bibitem{tversky1974judgment}
A.~Tversky, D.~Kahneman, Judgment under uncertainty: Heuristics and biases, Science 185~(4157) (1974) 1124--1131.
\newblock \href {https://doi.org/10.1126/science.185.4157.1124} {\path{doi:10.1126/science.185.4157.1124}}.

\bibitem{oskarsson2009s}
A.~T. Oskarsson, L.~Van~Boven, G.~H. McClelland, R.~Hastie, What's next? judging sequences of binary events., Psychological bulletin 135~(2) (2009) 262.
\newblock \href {https://doi.org/10.1037/a0014821} {\path{doi:10.1037/a0014821}}.

\bibitem{ayton2004hot}
P.~Ayton, I.~Fischer, The hot hand fallacy and the gambler's fallacy: Two faces of subjective randomness?, Memory \& Cognition 32~(8) (2004) 1369--1378.
\newblock \href {https://doi.org/10.3758/BF03206327} {\path{doi:10.3758/BF03206327}}.

\bibitem{benjamin2019errors}
D.~J. Benjamin, Errors in probabilistic reasoning and judgment biases, in: B.~D. Bernheim, S.~DellaVigna, D.~Laibson (Eds.), Handbook of Behavioral Economics: Applications and Foundations 2, Vol.~2, Elsevier, 2019, pp. 69--186.
\newblock \href {https://doi.org/10.1016/bs.hesbe.2018.11.002} {\path{doi:10.1016/bs.hesbe.2018.11.002}}.

\bibitem{rao2023predicting}
K.~Rao, R.~Hastie, Predicting outcomes in a sequence of binary events: Belief updating and gambler's fallacy reasoning, Cogn. Sci. 47~(1) (2023) e13211.
\newblock \href {https://doi.org/10.1111/cogs.13211} {\path{doi:10.1111/cogs.13211}}.

\bibitem{hahn2009perceptions}
U.~Hahn, P.~A. Warren, Perceptions of randomness: why three heads are better than four., Psychol. Rev. 116~(2) (2009) 454.
\newblock \href {https://doi.org/10.1037/a0015241} {\path{doi:10.1037/a0015241}}.

\bibitem{sun2010gambler}
Y.~Sun, H.~Wang, Gambler's fallacy, hot hand belief, and the time of patterns, Judgment and Decision Making 5~(2) (2010) 124--132.
\newblock \href {https://doi.org/10.1017/S193029750000098X} {\path{doi:10.1017/S193029750000098X}}.

\bibitem{chen2016decision}
D.~L. Chen, T.~J. Moskowitz, K.~Shue, Decision-making under the gambler's fallacy: Evidence from asylum judges, loan officers, and baseball umpires, The Quarterly Journal of Economics 131~(3) (2016) 1181--1242.
\newblock \href {https://doi.org/10.1093/qje/qjw017} {\path{doi:10.1093/qje/qjw017}}.

\bibitem{gilovich1985hot}
T.~Gilovich, R.~Vallone, A.~Tversky, The hot hand in basketball: On the misperception of random sequences, Cogn. Psychol. 17~(3) (1985) 295--314.
\newblock \href {https://doi.org/10.1016/0010-0285(85)90010-6} {\path{doi:10.1016/0010-0285(85)90010-6}}.

\bibitem{miller2018surprised}
J.~B. Miller, A.~Sanjurjo, Surprised by the hot hand fallacy? a truth in the law of small numbers, Econometrica 86~(6) (2018) 2019--2047.
\newblock \href {https://doi.org/10.3982/ECTA14943} {\path{doi:10.3982/ECTA14943}}.

\bibitem{rabin2002inference}
M.~Rabin, Inference by believers in the law of small numbers, The Quarterly Journal of Economics 117~(3) (2002) 775--816.
\newblock \href {https://doi.org/10.1162/003355302760193896} {\path{doi:10.1162/003355302760193896}}.

\bibitem{rabin2010gambler}
M.~Rabin, D.~Vayanos, The gambler's and hot-hand fallacies: Theory and applications, The Review of Economic Studies 77~(2) (2010) 730--778.
\newblock \href {https://doi.org/10.1111/j.1467-937X.2009.00582.x} {\path{doi:10.1111/j.1467-937X.2009.00582.x}}.

\bibitem{chater2003simplicity}
N.~Chater, P.~Vit{\'a}nyi, Simplicity: a unifying principle in cognitive science?, Trends Cogn. Sci. 7~(1) (2003) 19--22.
\newblock \href {https://doi.org/10.1016/S1364-6613(02)00005-0} {\path{doi:10.1016/S1364-6613(02)00005-0}}.

\bibitem{griffiths2003algorithmic}
T.~Griffiths, J.~Tenenbaum, \href{https://proceedings.neurips.cc/paper_files/paper/2003/hash/b06b5541a62ed438f956b662b4e1ec28-Abstract.html}{From algorithmic to subjective randomness}, Advances in Neural Information Processing Systems 16 (2003).
\newline\urlprefix\url{https://proceedings.neurips.cc/paper_files/paper/2003/hash/b06b5541a62ed438f956b662b4e1ec28-Abstract.html}

\bibitem{gauvrit2014algorithmic}
N.~Gauvrit, H.~Zenil, J.-P. Delahaye, F.~Soler-Toscano, Algorithmic complexity for short binary strings applied to psychology: A primer, Behav. Res. Methods 46~(3) (2014) 732--744.
\newblock \href {https://doi.org/10.3758/s13428-013-0416-0} {\path{doi:10.3758/s13428-013-0416-0}}.

\bibitem{kadanoff1966scaling}
L.~P. Kadanoff, Scaling laws for ising models near t c, Physics Physique Fizika 2~(6) (1966) 263.
\newblock \href {https://doi.org/10.1103/PhysicsPhysiqueFizika.2.263} {\path{doi:10.1103/PhysicsPhysiqueFizika.2.263}}.

\bibitem{wilson1975renormalization}
K.~G. Wilson, The renormalization group: Critical phenomena and the kondo problem, Rev. Mod. Phys. 47~(4) (1975) 773.
\newblock \href {https://doi.org/10.1103/RevModPhys.47.773} {\path{doi:10.1103/RevModPhys.47.773}}.

\bibitem{fisher1998renormalization}
M.~E. Fisher, Renormalization group theory: Its basis and formulation in statistical physics, Rev. Mod. Phys. 70~(2) (1998) 653.
\newblock \href {https://doi.org/10.1103/RevModPhys.70.653} {\path{doi:10.1103/RevModPhys.70.653}}.

\bibitem{bradde2017pca}
S.~Bradde, W.~Bialek, {PCA} meets {RG}, J. Stat. Phys. 167 (2017) 462--475.
\newblock \href {https://doi.org/10.1007/s10955-017-1770-6} {\path{doi:10.1007/s10955-017-1770-6}}.

\bibitem{koch2018mutual}
M.~Koch-Janusz, Z.~Ringel, Mutual information, neural networks and the renormalization group, Nat. Phys. 14~(6) (2018) 578--582.
\newblock \href {https://doi.org/10.1038/s41567-018-0081-4} {\path{doi:10.1038/s41567-018-0081-4}}.

\bibitem{gordon2021relevance}
A.~Gordon, A.~Banerjee, M.~Koch-Janusz, Z.~Ringel, Relevance in the renormalization group and in information theory, Phys. Rev. Lett. 126~(24) (2021) 240601.
\newblock \href {https://doi.org/10.1103/PhysRevLett.126.240601} {\path{doi:10.1103/PhysRevLett.126.240601}}.

\bibitem{kline2022gaussian}
A.~G. Kline, S.~E. Palmer, Gaussian information bottleneck and the non-perturbative renormalization group, New J. Phys. 24 (2022) 033007.
\newblock \href {https://doi.org/10.1088/1367-2630/ac395d} {\path{doi:10.1088/1367-2630/ac395d}}.

\bibitem{friston2010free}
K.~Friston, The free-energy principle: a unified brain theory?, Nat. Rev. Neurosci. 11~(2) (2010) 127--138.
\newblock \href {https://doi.org/10.1038/nrn2787} {\path{doi:10.1038/nrn2787}}.

\bibitem{meshulam2019coarse}
L.~Meshulam, J.~L. Gauthier, C.~D. Brody, D.~W. Tank, W.~Bialek, Coarse graining, fixed points, and scaling in a large population of neurons, Phys. Rev. Lett. 123~(17) (2019) 178103.
\newblock \href {https://doi.org/10.1103/PhysRevLett.123.178103} {\path{doi:10.1103/PhysRevLett.123.178103}}.

\bibitem{lieder2020resource}
F.~Lieder, T.~L. Griffiths, Resource-rational analysis: Understanding human cognition as the optimal use of limited computational resources, Behavioral and Brain Sciences 43 (2020) e1.
\newblock \href {https://doi.org/10.1017/S0140525X1900061X} {\path{doi:10.1017/S0140525X1900061X}}.

\bibitem{benjamin2017biased}
D.~J. Benjamin, D.~A. Moore, M.~Rabin, \href{https://www.nber.org/papers/w23927}{Biased beliefs about random samples: Evidence from two integrated experiments}, Tech. rep., National Bureau of Economic Research (2017).
\newline\urlprefix\url{https://www.nber.org/papers/w23927}

\bibitem{jona1975renormalization}
G.~Jona-Lasinio, The renormalization group: A probabilistic view, Il Nuovo Cimento B 26~(1) (1975) 99--119.
\newblock \href {https://doi.org/10.1007/BF02755540} {\path{doi:10.1007/BF02755540}}.

\bibitem{jona2001renormalization}
G.~Jona-Lasinio, Renormalization group and probability theory, Phys. Rep. 352~(4--6) (2001) 439--458.
\newblock \href {https://doi.org/10.1016/S0370-1573(01)00042-4} {\path{doi:10.1016/S0370-1573(01)00042-4}}.

\bibitem{kareev2000seven}
Y.~Kareev, Seven (indeed, plus or minus two) and the detection of correlations, Psychol. Rev. 107~(2) (2000) 397--402.
\newblock \href {https://doi.org/10.1037/0033-295X.107.2.397} {\path{doi:10.1037/0033-295X.107.2.397}}.

\bibitem{imry1975random}
Y.~Imry, S.-k. Ma, Random-field instability of the ordered state of continuous symmetry, Phys. Rev. Lett. 35~(21) (1975) 1399--1401.
\newblock \href {https://doi.org/10.1103/PhysRevLett.35.1399} {\path{doi:10.1103/PhysRevLett.35.1399}}.

\bibitem{binder1986spin}
K.~Binder, A.~P. Young, Spin glasses: Experimental facts, theoretical concepts, and open questions, Rev. Mod. Phys. 58~(4) (1986) 801--976.
\newblock \href {https://doi.org/10.1103/RevModPhys.58.801} {\path{doi:10.1103/RevModPhys.58.801}}.

\bibitem{rissanen1978modeling}
J.~Rissanen, Modeling by shortest data description, Automatica 14~(5) (1978) 465--471.
\newblock \href {https://doi.org/10.1016/0005-1098(78)90005-5} {\path{doi:10.1016/0005-1098(78)90005-5}}.

\bibitem{balasubramanian1997statistical}
V.~Balasubramanian, Statistical inference, {Occam's} razor, and statistical mechanics on the space of probability distributions, Neural Comput. 9~(2) (1997) 349--368.
\newblock \href {https://doi.org/10.1162/neco.1997.9.2.349} {\path{doi:10.1162/neco.1997.9.2.349}}.

\bibitem{machta2013parameter}
B.~B. Machta, R.~Chachra, M.~K. Transtrum, J.~P. Sethna, Parameter space compression underlies emergent theories and predictive models, Science 342~(6158) (2013) 604--607.
\newblock \href {https://doi.org/10.1126/science.1238723} {\path{doi:10.1126/science.1238723}}.

\bibitem{kac1963van}
M.~Kac, G.~E. Uhlenbeck, P.~C. Hemmer, On the van der waals theory of the vapor-liquid equilibrium. i. discussion of a one-dimensional model, J. Math. Phys. 4~(2) (1963) 216--228.
\newblock \href {https://doi.org/10.1063/1.1703946} {\path{doi:10.1063/1.1703946}}.

\bibitem{lebowitz1966rigorous}
J.~L. Lebowitz, O.~Penrose, Rigorous treatment of the van der waals-maxwell theory of the liquid-vapor transition, J. Math. Phys. 7~(1) (1966) 98--113.
\newblock \href {https://doi.org/10.1063/1.1704821} {\path{doi:10.1063/1.1704821}}.

\bibitem{cardy1996scaling}
J.~Cardy, Scaling and Renormalization in Statistical Physics, Cambridge University Press, Cambridge, 1996.
\newblock \href {https://doi.org/10.1017/CBO9781316036440} {\path{doi:10.1017/CBO9781316036440}}.

\bibitem{fisher1972critical}
M.~E. Fisher, S.-k. Ma, B.~G. Nickel, Critical exponents for long-range interactions, Phys. Rev. Lett. 29~(14) (1972) 917--920.
\newblock \href {https://doi.org/10.1103/PhysRevLett.29.917} {\path{doi:10.1103/PhysRevLett.29.917}}.

\bibitem{torquato2018hyperuniform}
S.~Torquato, Hyperuniform states of matter, Phys. Rep. 745 (2018) 1--95.
\newblock \href {https://doi.org/10.1016/j.physrep.2018.03.001} {\path{doi:10.1016/j.physrep.2018.03.001}}.

\bibitem{usher2001time}
M.~Usher, J.~L. McClelland, The time course of perceptual choice: The leaky, competing accumulator model, Psychol. Rev. 108~(3) (2001) 550--592.
\newblock \href {https://doi.org/10.1037/0033-295X.108.3.550} {\path{doi:10.1037/0033-295X.108.3.550}}.

\bibitem{costikyan2013uncertainty}
G.~Costikyan, Uncertainty in Games, MIT Press, Cambridge, MA, 2013.

\bibitem{elias2012characteristics}
G.~S. Elias, R.~Garfield, K.~R. Gutschera, Characteristics of Games, MIT Press, Cambridge, MA, 2012.

\bibitem{zhang2021effect}
Y.~Zhang, D.~V. Monteiro, H.-N. Liang, J.~Ma, N.~Baghaei, Effect of input-output randomness on gameplay satisfaction in collectable card games, in: 2021 IEEE Conference on Games (CoG), IEEE, 2021, pp. 01--05.
\newblock \href {https://doi.org/10.1109/CoG52621.2021.9619020} {\path{doi:10.1109/CoG52621.2021.9619020}}.

\bibitem{burns2004randomness}
B.~D. Burns, B.~Corpus, Randomness and inductions from streaks: ``gambler's fallacy'' versus ``hot hand'', Psychon. Bull. Rev. 11~(1) (2004) 179--184.
\newblock \href {https://doi.org/10.3758/BF03206480} {\path{doi:10.3758/BF03206480}}.

\bibitem{offerman2004whats}
T.~Offerman, J.~Sonnemans, What's causing overreaction? an experimental investigation of recency and the hot-hand effect, Scand. J. Econ. 106~(3) (2004) 533--554.
\newblock \href {https://doi.org/10.1111/j.0347-0520.2004.t01-1-00376.x} {\path{doi:10.1111/j.0347-0520.2004.t01-1-00376.x}}.

\bibitem{asparouhova2009inference}
E.~Asparouhova, M.~Hertzel, M.~Lemmon, Inference from streaks in random outcomes: Experimental evidence on beliefs in regime shifting and the law of small numbers, Manage. Sci. 55~(11) (2009) 1765--1783.
\newblock \href {https://doi.org/10.1287/mnsc.1090.1059} {\path{doi:10.1287/mnsc.1090.1059}}.

\bibitem{habeck2014bayesian}
M.~Habeck, Bayesian approach to inverse statistical mechanics, Phys. Rev. E 89~(5) (2014) 052113.
\newblock \href {https://doi.org/10.1103/PhysRevE.89.052113} {\path{doi:10.1103/PhysRevE.89.052113}}.

\bibitem{simon1955behavioral}
H.~A. Simon, A behavioral model of rational choice, Q. J. Econ. 69~(1) (1955) 99--118.
\newblock \href {https://doi.org/10.2307/1884852} {\path{doi:10.2307/1884852}}.

\bibitem{yu2005uncertainty}
A.~J. Yu, P.~Dayan, Uncertainty, neuromodulation, and attention, Neuron 46~(4) (2005) 681--692.
\newblock \href {https://doi.org/10.1016/j.neuron.2005.04.026} {\path{doi:10.1016/j.neuron.2005.04.026}}.

\bibitem{behrens2007learning}
T.~E.~J. Behrens, M.~W. Woolrich, M.~E. Walton, M.~F.~S. Rushworth, Learning the value of information in an uncertain world, Nat. Neurosci. 10~(9) (2007) 1214--1221.
\newblock \href {https://doi.org/10.1038/nn1954} {\path{doi:10.1038/nn1954}}.

\bibitem{barberis1998model}
N.~Barberis, A.~Shleifer, R.~Vishny, A model of investor sentiment, J. Financ. Econ. 49~(3) (1998) 307--343.
\newblock \href {https://doi.org/10.1016/S0304-405X(98)00027-0} {\path{doi:10.1016/S0304-405X(98)00027-0}}.

\bibitem{bouchaud2013crises}
J.-P. Bouchaud, Crises and collective socio-economic phenomena: simple models and challenges, J. Stat. Phys. 151 (2013) 567--606.
\newblock \href {https://doi.org/10.1007/s10955-012-0687-3} {\path{doi:10.1007/s10955-012-0687-3}}.

\end{thebibliography}

\end{document}